\pdfoutput=1
\documentclass[11pt,a4paper]{article}
\usepackage[T1]{fontenc}
\usepackage{amsmath}
\usepackage{amssymb}
\usepackage{graphicx}
\usepackage{booktabs}
\usepackage{tabularx}
\usepackage{geometry}
\usepackage{authblk}
\usepackage[hidelinks]{hyperref}
\title{\textbf{LeaRes: Agentic Airway Flow Simulation at Population Scale}}

\author[1]{Thomas Sharp}
\author[1]{Manash Pratim Borthakur}
\author[2]{Fabio Sterpone}
\author[1,3]{Simone Melchionna\thanks{Corresponding author. Email:
\texttt{simone.melchionna@medlea-tech.com}.}}
\affil[1]{MedLea Srl, Via A. Poliziano 76, 00184 Rome, Italy}
\affil[2]{Universit\'e Paris Cit\'e, CNRS, Laboratoire de Biochimie Th\'eorique, 13 rue Pierre et Marie Curie, F-75005 Paris, France}
\affil[3]{Istituto per le Applicazioni del Calcolo ``M.~Picone'', Consiglio Nazionale delle Ricerche, Via dei Taurini 19, 00185 Rome, Italy}
\date{}

\begin{document}

\maketitle

\begin{abstract}
\noindent
Patient-specific simulation of airway flow could inform the pulmonological assessment of
ventilation and the design of inhaled therapies, but it has stayed in specialist laboratories because every step from a
clinical scan to a simulation needs expert work. We present LeaRes, a cloud platform in which
the analysis is requested in ordinary language and the case is carried from computed-tomography
(CT) intake through segmentation, reconstruction, simulation and reporting, with an automatic
check after each stage. The flow engine is a lattice Boltzmann solver on Cartesian voxel grids,
which need no manual meshing. On the SimInhale benchmark it agreed with a published unsteady
Reynolds-averaged solution along three measurement paths and on six planes. The pipeline was
then run in batch on 46 routine clinical CT scans: the checks accepted 45 reconstructions,
whose distal trees were regularised automatically to 30--120 outlets each, and the cohort
was simulated at 15 and 30~litres per minute. Airway calibres decreased at
the rate of the Weibel cast through the fifth generation and levelled off from the seventh,
as in independent in vivo CT measurements. Doubling the flow rate raised the pressure drop by
a factor of 3.8 (cohort median); the resistances of the truncated trees, 1.0 and
1.9~cmH$_2$O/(L/s), are not whole-airway resistances, and on one geometry halving the grid
spacing lowered the pressure drop by 38\%, so the absolute values are upper estimates. The friction factor
followed a power law in Reynolds number, two to three times the Poiseuille value at a Reynolds
number of 100 and at the level, though not the slope, of the estimate of Pedley and
co-workers. At 30~litres per minute the turbulent kinetic energy in the mid generations
differed by an order of magnitude between patients, a variability that a single idealised
geometry cannot show.
\end{abstract}

\vspace{0.5em}

\section{Introduction}

The mechanics of airflow in the conducting airways shape how inhaled drugs reach their
target, how narrowing or deformation of the trachea and main bronchi changes the work of
breathing, and how structural disease perturbs ventilation. Numerical simulation of this
airflow has matured into a quantitatively reliable tool over the past two decades, with
careful studies reproducing the turbulent laryngeal jet, the secondary flows generated at
each bifurcation, and the subject-to-subject variability of intrathoracic
flow~\cite{lin2007,choi2009,kleinstreuer2010}. In silico models are now accurate enough to
substitute for measurements that are difficult or impossible to obtain in
vivo~\cite{martonen2012,nowak2003}. Despite this maturity, simulation has had almost no
presence in routine clinical practice.

Achieving this accuracy in the conducting airways is demanding because the domain
is geometrically complex. The bronchial tree is a densely branched network whose passages
span more than an order of magnitude in calibre and turn sharply at every generation, so
that constructing a body-fitted computational mesh that resolves both the proximal trachea
and the distal branches is laborious and strongly operator-dependent~\cite{kleinstreuer2010,martonen2012}.
The flow itself is transitional, dominated by the laryngeal jet and by separation at
successive bifurcations, which places the turbulence treatment (Reynolds-averaged or
large-eddy) under scrutiny and makes the results sensitive to modelling choices. These
difficulties have motivated community benchmarking: the SimInhale initiative assembled an
experimentally characterised geometry and a coordinated comparison of in silico methods
to expose this variability~\cite{koullapis2018,lizal2015}, and subsequent critical
analyses have shown that mesh strategy and boundary treatment can shift the predicted
velocity and turbulence fields appreciably even on the same benchmark~\cite{spasov2024}. The
same geometric complexity governs the downstream problem of aerosol deposition, which has
been studied extensively as the principal clinical application of airway
simulation~\cite{nowak2003,kleinstreuer2010}. An alternative to body-fitted meshing is
offered by mesoscopic lattice Boltzmann methods, which operate on regular Cartesian grids and
have become a mature route to flows in geometrically intricate and biological
domains~\cite{benzi1992,qian1992,bernaschi2019}, including the still more convoluted geometry
of the upper airways: the same approach has been applied to airflow and particle transport in
the human nasal cavity~\cite{borthakur2021}. Their natural compatibility with voxelised
anatomy is what we exploit here. In parallel, deep-learning segmentation has advanced to the
point where airway-lumen extraction from heterogeneous clinical CT can be automated
reliably~\cite{isensee2021}. The ingredients for automated, accurate airway simulation
therefore exist; what has been missing is their integration into a pipeline that a
non-specialist can drive.

The broader move toward agentic, language-driven automation of scientific
workflows~\cite{renscientificagents2025,scientificworkflows2025} has very recently reached
computational fluid dynamics, through large-language-model multi-agent frameworks that turn a
stated request into solver configuration, meshing and
post-processing~\cite{metaopenfoam2024,foamagent2025,openfoamgpt2025}. These frameworks
establish that language-driven simulation is feasible, but they target general-purpose
engineering solvers acting on geometries that are already prepared, and they stop at the
numerical setup; none spans the medical-imaging front of the problem (segmentation, surface
reconstruction and anatomical zoning) or carries a patient case through to a clinical result.
That end-to-end span, from the raw clinical scan to the patient-specific flow field and report,
is the scope of the platform described here.

The obstacle is not accuracy but operability. Producing a single patient-specific result
requires a chain of specialised steps: an expert segments the airway lumen from the CT
volume, repairs and smooths the surface, constructs a volumetric mesh that resolves
passages spanning more than an order of magnitude in diameter, assigns boundary conditions,
supervises a solver to convergence, and finally extracts clinically meaningful quantities.
Each step demands judgement and tooling that few hospitals possess, and together they
consume substantial skilled labour for every case. This cost makes case-by-case
analysis impractical and population-scale analysis effectively impossible, so the
substantial knowledge embedded in airway flow simulation has stayed in the laboratory.

We argue that the main barrier to clinical use is the expert time that each case requires,
more than the speed of the solver or the fidelity of the model. LeaRes is built around \emph{agentic orchestration}: the entire
multi-stage workflow is driven by high-level intent expressed in natural language rather
than by manual operation of specialist software. A clinician states what they want, by
voice or text, in terms such as ``segment this airway and simulate breathing at rest and
on exertion''; the platform then plans and executes every downstream step on its own,
monitors each stage, recovers from failures, and returns a finished result. Nothing in the
pipeline requires the user to understand meshing, the definition of inlet and outlet
boundaries, turbulence modelling or solver configuration. The number of cases that can be analysed then no longer depends on the availability of
expert time.

Two further design choices make full automation feasible. First, the flow engine
discretises the airway domain on regular Cartesian voxel grids rather than on
body-fitted unstructured meshes. Voxelisation of an arbitrarily branched lumen is a robust,
automatic operation, which eliminates the manual mesh-construction step that is the
principal bottleneck and the principal source of operator-dependent variability in
conventional workflows. Second, segmentation is performed by a deep-learning model that
generalises across the heterogeneity of clinical imaging~\cite{wu2025,zhang2023atm}, so that the
pipeline accepts scans acquired under ordinary clinical protocols without manual tuning.

In this paper we report the validation and first population-scale deployment of LeaRes. We
verify the flow engine against the SimInhale benchmark, an experimentally characterised
airway geometry that serves as a community reference for respiratory flow
simulation~\cite{koullapis2018,lizal2015}. We then run the same pipeline in batch on
46 routine clinical CT scans, of which its automatic checks accepted 45, characterise the
morphometry of the 45 accepted geometries
against the classical Weibel model~\cite{weibel1963} and independent in vivo CT
measurements~\cite{montaudon2007}, and quantify the population-scale
variability of airway aerodynamics at two physiological flow rates. We also report what the
automation did and did not do on this cohort: which scan the checks stopped and why, where a
per-case setting was still needed, and how sensitive the simulated pressure drop is to the
grid spacing and to the Mach number.

This paper is limited to validating the airway fluid dynamics: the velocity field, the
division of flow among the branches and the pressure losses, on which any downstream analysis
rests. A companion study will apply the same pipeline to aerosol deposition across a patient
population.

\section{The LeaRes Agentic Platform}
\label{sec:platform}

In LeaRes, multi-stage simulation workflows are commanded through natural language and
executed without manual intervention. This section describes how that orchestration works;
the numerical methods it coordinates are detailed in the following section.

\begin{figure}[h!]
\centering
\includegraphics[width=\textwidth]{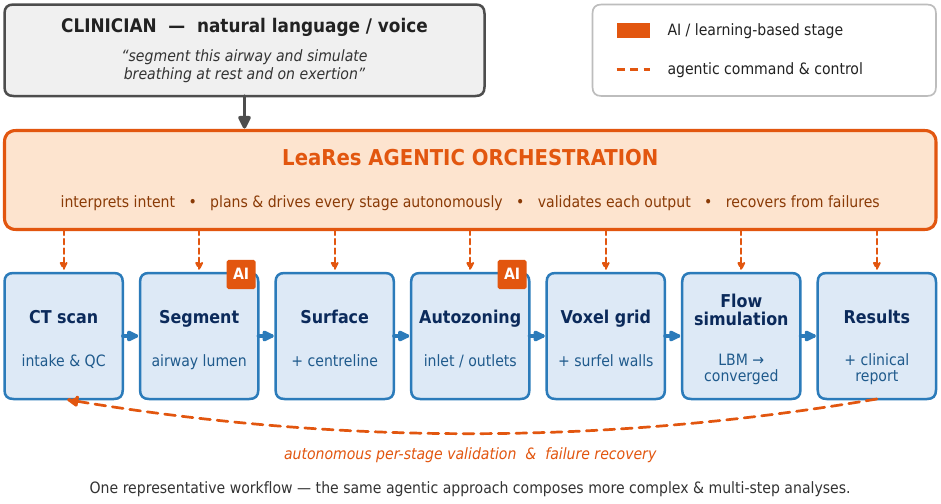}
\caption{The LeaRes agentic workflow. A clinician issues a request in natural language or by
voice; the agentic orchestration layer then interprets the intent and drives the full
pipeline autonomously, from CT intake and AI segmentation through automatic anatomical
zoning (inlet and outlet assignment), voxel discretisation,
and flow simulation, to the final clinical report. Each stage is validated automatically and
failures are recovered without human input (dashed return path). This is one representative
workflow; the same agentic approach composes more complex, multi-step analyses.}
\label{fig:pipeline}
\end{figure}

Figure~\ref{fig:pipeline} summarises the platform end to end. A clinical request expressed in
ordinary language drives an agentic orchestration layer that plans and executes every stage,
from CT intake through segmentation, anatomical zoning, discretisation and simulation to the
clinical report, validating each output and recovering from failures on its own. The figure
depicts a single representative airway-simulation workflow; the same orchestration mechanism
composes substantially more complex, multi-step analyses without any change to how it is
driven.

\subsection{A modular simulation pipeline}
\label{sec:modular}

Underlying the platform is a simulation pipeline built as a sequence of self-contained
modules, each of which consumes the artefact produced by the preceding stage and emits a
validated artefact for the next: CT intake, airway-lumen segmentation, watertight-surface
reconstruction, centreline and branch-topology extraction, anatomical zoning (inlet and
outlet assignment), Cartesian voxel discretisation (uniform, or locally refined in several resolution levels), flow solution, and post-processing into
clinical quantities. The ordering is fixed by data dependency:
a domain cannot be zoned before its surface and topology exist, nor discretised before it is
zoned, nor solved before it is discretised. For any given result there is therefore a
well-defined chain of prerequisite stages that must each have completed and passed its check.

The modularity is in how the stages are invoked. Each module is
an independent operation with its own inputs, outputs and overridable parameters, and it can
be run on its own whenever its upstream artefacts already exist, so that the pipeline is
recomposable rather than monolithic. A geometry that has already been segmented and zoned can
be re-solved at a new flow rate, or under a different outlet-pressure strategy, without
repeating segmentation: only the simulation and post-processing modules re-run. A model can
be re-zoned with a different grouping of the distal terminations and then re-meshed and
re-solved while the segmentation is left untouched. The segmentation module alone can be swept
across an entire cohort to build a morphometric dataset with no flow solution at all. A device
such as a stent or a catheter can be introduced into an existing geometry and the flow
recomputed around it, re-entering the pipeline at the discretisation stage. Each of these is a
different traversal of the same modules, chosen by which artefacts already exist and which
quantities are requested; concrete natural-language forms of these traversals are listed in
the availability section.

This modular structure is a property of the simulation engine and its programmatic interface,
not of the agentic layer. The same modules can be composed in the same orders by a script or
an API client with no agent involved at all. The natural-language agent described next is a
layer of \emph{functional ergonomics} on top of this pipeline: it chooses and parameterises a
valid traversal from a stated intent, but it neither defines the modules nor relaxes the
ordering their data dependencies impose. We keep the two separate: the flexibility
comes from the recomposable modules, the accessibility from the language interface.

\subsection{Natural-language control of the workflow}

Because the pipeline is modular, driving it still requires deciding which modules to run, in
what order and with what parameters. A clinician does not have that expertise and should not
need it; the agentic layer supplies it. A user interacts with
LeaRes by stating intent, not by operating tools. A request such as
``reconstruct this trachea, simulate airflow at 15 and 30 litres per minute, and report the
pressure loss across each generation'' is interpreted by the platform, which decomposes it
into the concrete sequence of operations required to satisfy it. The same request can be
issued by voice during a clinical consultation or as text in a batch instruction covering
many patients. Because the interface is the clinical question rather than the software, a
pulmonologist, respiratory physiologist or technician can request a patient-specific simulation without
operating the simulation software, so that the analysis can be requested where the clinical
questions arise.

\begin{figure}[h!]
\centering
\includegraphics[width=\textwidth]{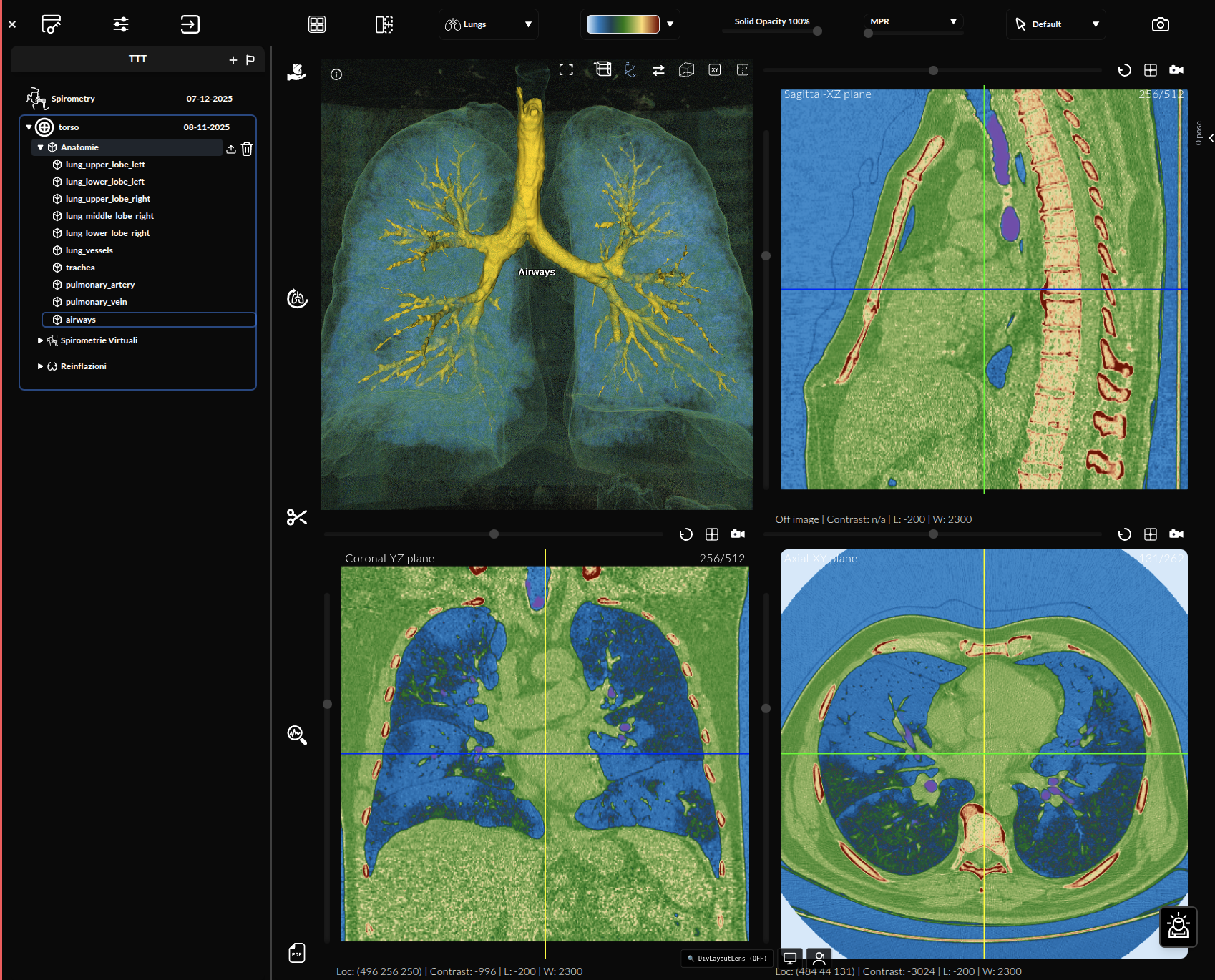}
\caption{The LeaRes browser interface. A single web application provides radiological
navigation of the CT study (axial, coronal and sagittal planes, here with the segmented
anatomy overlaid) alongside the three-dimensional reconstruction of the airway tree (top
centre) and the anatomical structure list (left), together with the setup of simulations,
interactive data analysis and the agentic, natural-language control of the workflow. The
platform requires no local installation.}
\label{fig:ui}
\end{figure}

LeaRes runs as a cloud service in a web browser, and can be deployed on public cloud
infrastructure or, where data-governance or patient-privacy requirements demand it, within a
private, institution-hosted cloud. The same interface supports radiological navigation of the
CT study (the axial, coronal and sagittal planes and the three-dimensional reconstruction of
the airways), the setup and launch of simulations, the analysis of the results, and the
natural-language control of the workflow (Figure~\ref{fig:ui}).

\subsection{Autonomous orchestration of the pipeline}

Once intent has been interpreted, the platform drives the full pipeline without further
human input. It ingests the CT study and verifies that the acquisition is adequate for
reconstruction; it segments the airway lumen and reconstructs a watertight surface; it
extracts the centreline and branch topology; it recognises the anatomical role of each
region of the tree and automatically zones the model, designating the proximal tracheal
inlet and the distal outlets and assigning their boundary conditions without the user
selecting or labelling a single surface; it discretises the domain on a Cartesian voxel
grid; it runs the flow simulation to convergence; and it computes and formats the clinical
quantities requested. Each stage is governed by automated checks that decide whether its
output is acceptable before the next stage begins. When a stage produces a result that fails
its check, the platform responds on its own, for example by refining the discretisation when
a simulation has not converged or by flagging a case for review when a scan is too truncated
to reconstruct. Each case is thus checked as it proceeds, which unattended operation on many cases requires. Every case carries a complete record of the software version, the
convergence history and the parameters used, so that any result can be reproduced exactly
and independently audited.

Two distinct kinds of failure must be contained for unattended operation to be trustworthy:
failures inside a stage, and misinterpretation of the request itself. Stage failures are
handled by explicit mechanisms rather than left to chance. A transient fault, such as a timed-out
service or a dropped connection, is retried with exponential backoff, whereas an error that is
permanent for the given input fails fast instead of retrying uselessly; if one stage fails
repeatedly, a circuit breaker trips after a few consecutive failures and holds for a cooldown
interval, so that a single pathological case cannot stall an entire batch. A simulation that
has not met its convergence criterion triggers a refinement of the discretisation and a re-run,
while a scan too truncated to yield a watertight lumen, or a segmentation that fails its
plausibility checks, cannot pass its gate and the case is set aside for human review rather
than carried forward as a spurious result. Misinterpretation of the natural-language request is
made safe by that same gating: the plan the agent derives from an instruction is an explicit,
inspectable sequence of module calls, an ambiguous or under-specified request elicits a
clarification rather than a silent assumption, and because every module validates its inputs and
outputs, a misread instruction surfaces as an unmet precondition or an out-of-range
parameter, that is a failed gate, rather than as a plausible but wrong answer. Patient identifiers are
removed before any text reaches a cloud language model, so that conversational control does not
become a path by which protected health information leaves the institution.

\subsection{Why automation enables population scale}

The practical consequence of this design is a change in what limits throughput. In a
conventional workflow, the number of cases that can be analysed is bounded by the
availability of expert labour, because every case consumes expert time at every stage. Under
automated orchestration the expert no longer works on every stage of every case, and
throughput is bounded mainly by available computation, which is elastic. A single case and an entire
institutional cohort therefore differ only in how much hardware is allocated, not in how much
skilled human attention is required. This is the mechanism by which a procedure that
needs specialist work on every patient becomes an operation that runs in parallel across a
cohort, with expert attention kept for the cases the checks set aside.

\section{Methods}

\subsection{Imaging data and cohort}

Forty-six chest CT scans acquired in routine clinical practice were submitted to the pipeline.
Its automatic checks accepted 45 airway geometries and stopped one
(Section~\ref{sec:record}); the 45 accepted geometries form the cohort analysed in this paper.
The scans were
acquired on several GE and Siemens scanners under heterogeneous clinical protocols rather than
a single controlled acquisition. In the 45 scans of the cohort the reconstructed slice
thickness varies from 0.625 to 1.5~mm and the in-plane pixel spacing from 0.29 to 0.89~mm, and
the reconstruction kernels cover the standard-to-sharp range typical of thoracic imaging; the
scan that was stopped has 2.0~mm slices. This variability is far broader than the uniform,
high-resolution imaging on which idealised simulation studies are usually built. No scan was
selected or removed by hand on the basis of acquisition parameters, anatomical variation or
disease. The data are de-identified, and each case was tracked with a complete processing
record.

\subsection{Segmentation and geometry reconstruction}
\label{sec:segmentation}

The airway lumen was segmented automatically with TfeNet, a convolutional network designed for
tubular structures~\cite{wu2025}. Its direction-aware convolutions rotate elongated kernels so
that they follow the local axis of the airway, which helps the network keep thin branches
connected where an isotropic kernel loses them. The weights were trained on the public
ATM'22 airway benchmark, which gathers annotated chest CT from several sites and
scanners~\cite{zhang2023atm}; the scans of our cohort are not part of that dataset. The model
is applied as a fixed, deterministic inference step: it does not adapt to, or learn from, the
cases it processes at deployment, and its robustness to unseen data comes from the diversity
of the training distribution.

The segmentation proceeds as follows. A separate network first segments the lungs, and the
CT volume is cropped to their bounding box, with a margin that keeps the trachea; the cropped
volume is resampled to an isotropic spacing of 0.6 to 0.8~mm. The airway network is evaluated
on overlapping windows of $128^3$ voxels with a stride of 64, in two versions of different
size, and a voxel is assigned to the lumen when either version gives it a probability of at
least 0.5. Voxels denser than $-300$ Hounsfield units are then removed, since the lumen holds
air, a morphological closing bridges gaps of one voxel, and the largest connected component
is kept. The surface of this mask is extracted with marching cubes and smoothed with a
windowed-sinc filter that does not shrink it. The trachea was then cut below the
glottis, perpendicular to the centreline, at the first cross-section close enough to circular;
this cut is the flow inlet. In five of the 45 cases of the cohort the default criterion placed the
cut in the flattened glottic region or found no acceptable section, and the cut was moved 6 to
15~mm further down with a relaxed circularity threshold, set per case. This is the only
per-case setting used in the cohort. A reconstruction then had to pass three checks before it
could proceed: the cut must give a single inlet and at least two terminations; the tree must
not be degenerate, which is tested by requiring the smallest side of its bounding box to exceed
20~mm; and the tree must end in at least five distal terminations. A case that failed a check
was stopped and left for human review. These checks are coarse. They catch a reconstruction
that is not an airway tree, but they do not verify the calibre or the completeness of a tree
that passes. From the accepted lumen the
platform extracted the centreline together with the branch topology. The zoning of the model
was automatic: the tracheal cut became the flow inlet and the distal ends of the tree, rebuilt
as described in Section~\ref{sec:regularisation}, became the outlets, and the corresponding
boundary conditions were assigned without any operator input. In a
conventional workflow the tagging of boundary surfaces is a manual task that presupposes
familiarity with the solver and with fluid-dynamic boundary conditions. The scale of this
task is easily underestimated: a tree resolved through ten to twelve generations can present
on the order of seventy distal outlets, each of which would otherwise have to be located and
tagged individually, a tedious and error-prone task (the cohort has 30 to 120 outlets per
patient). Here it instead follows directly
from the model's recognition of the anatomy, the platform assigning all of these outlets
autonomously. This automatic zoning is one of the steps that allows a clinician, rather than
a computational engineer, to drive a complete simulation: the user identifies the patient,
not the inlet and outlet faces. For every branch the local
calibre was measured as the diameter of the maximum sphere that can be inscribed within the
lumen along the centreline, a definition that is robust to non-circular cross-sections and to
the irregular surfaces of pathological airways. These per-branch calibres, organised by
airway generation, formed the basis of the morphometric analysis.

\subsection{Regularisation of the distal airways}
\label{sec:regularisation}

\begin{figure}[h!]
\centering
\includegraphics[width=\textwidth]{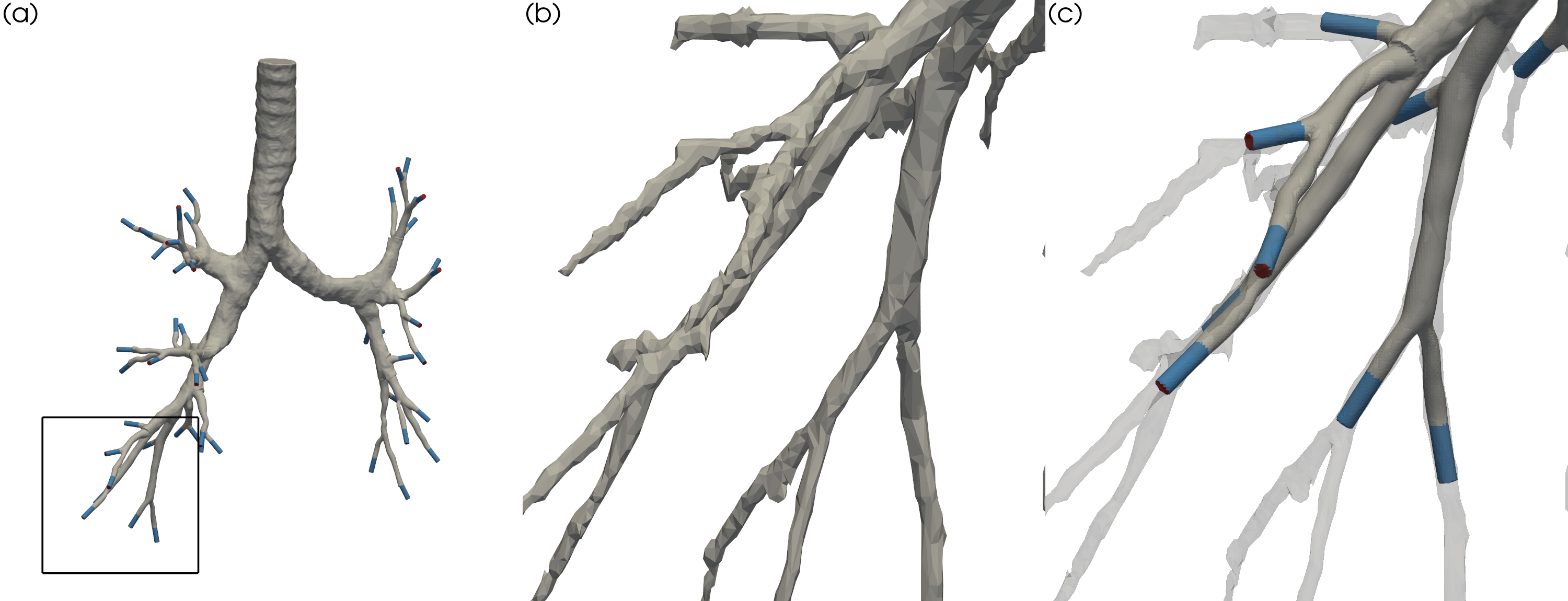}
\caption{Regularisation of the distal airways in one geometry of the cohort. (a) The tree
after regularisation, with the terminals in blue and the outlet faces in red; the frame marks
the region of the detail. (b) The detail on the surface as segmented: the distal branches are
irregular and end in closed tips. (c) The same detail after regularisation. Each branch is
cut where its diameter falls to 2~mm and continued by a straight cylindrical terminal closed
by a flat outlet face; between the wider airways and the cut the wall is a smooth tube that
follows the measured calibre. The segmented surface is shown in transparency.}
\label{fig:terminals}
\end{figure}

The segmented surface is not a good flow domain at its distal end. A branch stops where the
CT stops resolving it. Its last millimetres are a few voxels wide and irregular in section,
and it ends in a closed dome whose position reflects the image and not the anatomy
(Figure~\ref{fig:terminals}b). An outlet placed on such a tip has an arbitrary shape and
orientation, and a tip that receives no outlet leaves a blind branch in which the air is at
rest. The distal part of every geometry is therefore rebuilt before discretisation. The
procedure is automatic and uses the same parameters for all cases.

The calibre is first made a smooth function of the position along the tree. On every
centreline path from the trachea to a tip, the position is smoothed with a Gaussian filter of
1.5~mm standard deviation and the inscribed-sphere radius with a median filter over 4~mm
followed by a Gaussian filter of 1~mm. Each path is then cut at the first point beyond which
the smoothed diameter stays below 2~mm, and everything distal to the cut is removed; a
stretch shared with a wider sibling path is kept. Where the smoothed diameter stays below
4~mm down to the cut, the segmented wall is replaced by the envelope of spheres of the
smoothed radius centred on the smoothed centreline, that is by a tube of circular section
that follows the measured calibre without the voxel-scale irregularities of the segmentation.
The wall of the wider, proximal airways is left as segmented. Finally each cut is continued
by a straight cylinder of the radius found at the cut, three diameters long and aligned with
the local axis, and closed by a flat face perpendicular to it. This face is the outlet. A
terminal that would run into a neighbouring lumen is shortened until it is 1~mm clear of it.
The parts are combined as signed-distance fields on a grid of 0.3~mm spacing, and the surface
is their zero level (Figure~\ref{fig:terminals}c).

The threshold of 2~mm was chosen for two reasons. On the 0.25~mm grid of the cohort
simulations a 2~mm branch spans eight cells, the least with which the flow in a tube can be
represented at all.
And a diameter of 2~mm is the mean calibre of the sixth generation, where the CT still finds
two thirds of the branches of a dichotomous tree; one generation deeper it finds less than
one third (Section~\ref{sec:morphometry}). The part removed is therefore the part of the tree
that the image samples incompletely. After regularisation every distal end of the tree is an outlet of
circular section, 1.9 to 2.0~mm in diameter, at the end of a straight tube. The cohort has
3151 such outlets, between 30 and 120 per patient. The lumen volume falls from 48.2 to
42.8~mL on average. The regularisation acts on the flow domain only: the morphometric
comparisons of Section~\ref{sec:morphometry} are made on the trees as segmented.

\subsection{Flow engine and discretisation}

Airflow was computed with the LeaRes flow engine, a lattice Boltzmann solver on regular
Cartesian voxel grids~\cite{qian1992,benzi1992,bernaschi2019}. The Cartesian grid is central to
the platform. The conducting airways form a densely branched tree whose passages span a wide
range of diameters and orientations, and building a body-fitted unstructured mesh for such a
domain is the step that, in conventional workflows, most needs an expert and most varies
between operators. Voxelising the same domain is direct and automatic, so discretisation can
proceed without supervision. Where passages narrow the grid can be refined locally, in several
resolution levels. The collision step is stabilised with the entropic lattice Boltzmann
method~\cite{karlin1999,boghosian2001,ansumali2002,succi2002}: where the populations of a node
are far from equilibrium, the relaxation time is locally increased so that the discrete $H$
function does not increase, and elsewhere the scheme reduces to the single-relaxation-time
collision; the non-equilibrium part of the populations is in addition projected onto its
hydrodynamic moments before relaxation (Appendix~\ref{app:lbm}).

\begin{figure}[h!]
\centering
\includegraphics[width=\textwidth]{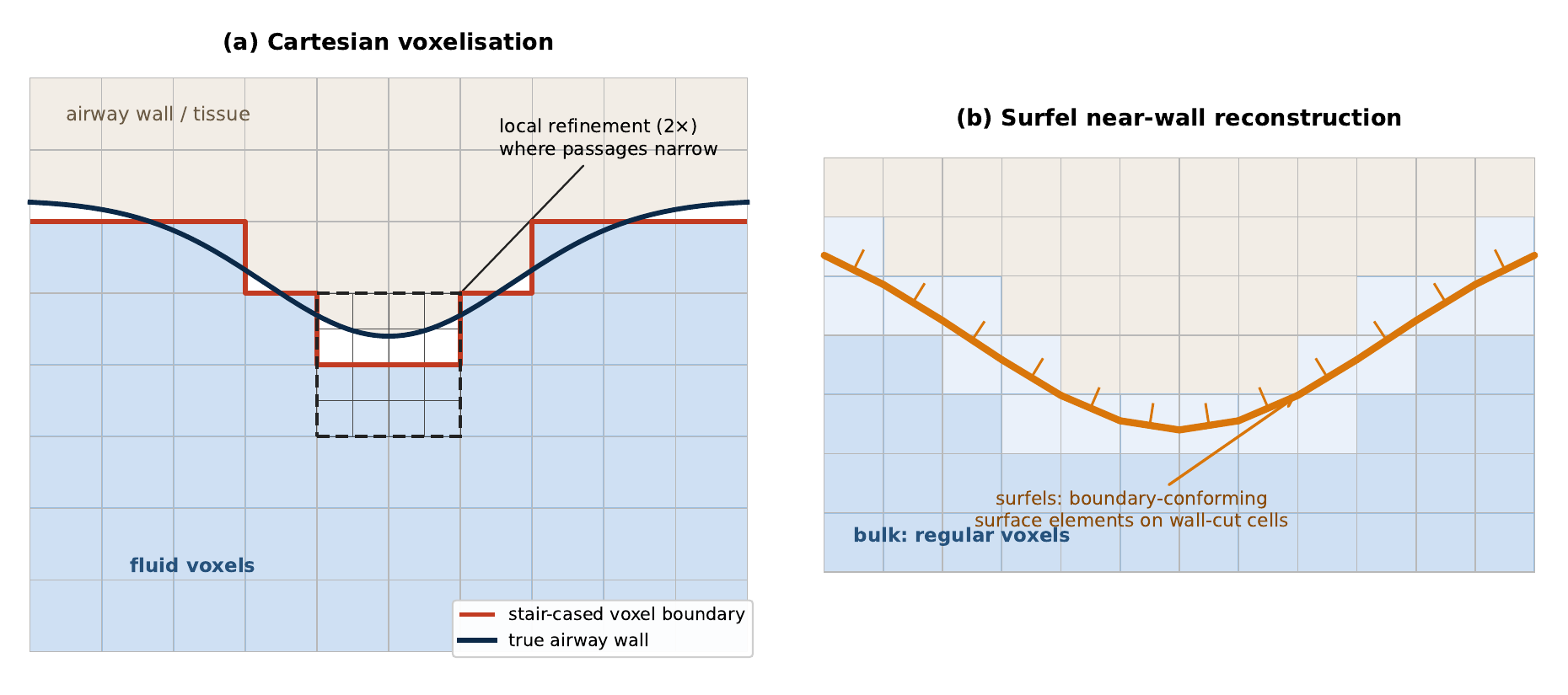}
\caption{Discretisation of the airway domain. (a) The lumen is discretised on a regular
Cartesian grid: cells whose centres lie inside the lumen are fluid voxels (blue), the rest are
solid (tissue). A plain voxelisation would represent the curved wall as the stair-cased
boundary (red), which degrades the near-wall flow; where a passage narrows the grid is locally
refined (here $2\times$; dashed block), so that distal branches can be resolved more finely
than the trachea (multi-resolution, Section~\ref{sec:multigrid}). (b) In the cells the wall crosses, the boundary is reconstructed as
surfels (orange), boundary-conforming surface elements that follow the true lumen, each
carrying the local wall orientation, so that the bulk retains the simplicity of a voxel grid
while the wall retains the fidelity of a body-fitted discretisation.}
\label{fig:voxsurf}
\end{figure}

A purely voxelised wall represents the curved airway surface as a staircase. To improve on this
without abandoning the Cartesian grid, the engine can reconstruct the cells crossed by the wall
as boundary-conforming surface elements, or surfels~\cite{chen1998}, that follow the true
geometry of the lumen (Figure~\ref{fig:voxsurf}). The bulk of the domain keeps the simplicity
of a voxel grid and the wall gains the fidelity of a body-fitted discretisation. The grids used
for the benchmark and for the cohort are described below.

The engine is a multi-resolution solver. The domain can be divided into regions, each with
its own lattice, and the spacing and the time step of adjacent regions differ by a factor of
two, so that the lattice velocity and the Mach number are the same everywhere; the relaxation
time of each lattice is set so that the physical viscosity is the same. All lattices are
derived from one voxelisation at the finest spacing, and the nodes of a coarse lattice
coincide with every second node of the finer one. Adjacent regions overlap by two coarse
steps. In the overlap the fine lattice receives from the coarse one the density, the velocity
and the non-equilibrium part of the populations, interpolated in space with a four-point
cubic rule~\cite{lagrava2012} and linearly in time, since the fine lattice takes two steps for
each coarse step; the non-equilibrium part is rescaled with the ratio of the relaxation
times~\cite{dupuis2003}. The coarse lattice receives the fine solution restricted with a
full-weighting average. Interpolation does not conserve mass exactly, so the solver measures
at every coarse step the mass that the interface creates or removes and returns it as a
density correction on the coarse nodes of the interface, and one pressure reference holds for
all lattices. In an airway tree this allows a coarse lattice in the trachea and main bronchi,
where the lumen is tens of cells wide, and a fine one in the distal branches
(Figure~\ref{fig:multigrid_velocity}c); Section~\ref{sec:multigrid} compares the two discretisations
on geometries of the cohort.

Each simulation was run with the tracheal inlet driven at a prescribed inspiratory flow rate
and the distal terminations treated as pressure outlets. The outlet pressures followed one of
two strategies, depending on whether per-outlet experimental flow data were available, as
described below.

\subsection{Benchmark validation}

Before applying the pipeline to patient data we verified the flow engine against the
SimInhale benchmark, an experimentally characterised airway geometry adopted by the
respiratory-simulation community as a common reference~\cite{koullapis2018,lizal2015}. The
benchmark was simulated at its standard steady inhalation flow rate of 60~litres per minute,
on a grid of order $8\times10^{6}$ voxels, comparable to the $\sim$8-million-cell meshes used
in the reference OpenFOAM~\cite{openfoam} study of Spasov et al.~\cite{spasov2024}, so that the comparison is
made at a matched level of spatial resolution.
Verification compared the simulated velocities at the numbered cross-sections along the
benchmark's three measurement paths, and the velocity fields on its reference planes, against
published reference data.

Because the benchmark provides the experimentally measured flow rates through its outlets,
the outlet pressures here were not fixed in advance but adapted dynamically: over an initial
adaptation interval each outlet pressure was adjusted until the simulated branch flows
converged to the measured values (the procedure is detailed in Appendix~\ref{app:adapt}). The experimental flow division is therefore reproduced
through this adaptive pressure boundary condition, while the velocity profiles along the
measurement paths provide the independent test of the simulated flow field.

\subsection{Cohort simulation and morphometric analysis}

The 45 patient geometries were each simulated at two inspiratory flow rates, 15~litres per
minute for quiet breathing and 30~litres per minute for moderate exertion. Per-outlet flow
rates are not available for clinical geometries, so the same pressure was imposed at all
outlets, and the tracheal inlet was driven with a uniform velocity profile. The flow rate
actually delivered, which we obtained by integrating the simulated velocity over a section of
the trachea, differed from the nominal value by $-7.0$ to $+19\%$ (median $-0.4\%$); the
resistances reported below use the delivered value. The patient grids have a uniform spacing of
0.25~mm and a plain voxel wall, without the surfel reconstruction. The trachea then spans about
58 cells across its inscribed diameter and a terminal branch eight; the grids contain 1.4 to
4.5 million fluid nodes (median 2.4). Air was given a kinematic
viscosity of $1.66\times10^{-5}$~m$^2$/s, the lattice Mach number was 0.025, and no subgrid
turbulence model was used. Each run covered 1~s of physical time at 15~litres per minute and
0.5~s at 30, which is the same number of flow-through times, and the mean fields and the
turbulent kinetic energy were accumulated over the second half of the run; the pressure drops
reported below are differences of these time-averaged fields. Appendix~\ref{app:lbm} gives the
relaxation times, the boundary conditions and the statistical convergence of these averages. The simulations
ran on the NVIDIA A30 GPU nodes of the AMELIA cluster (CNR-IAC, Naples), one GPU per run; the GPU implementation of the solver is described
in~\cite{sharp2026gpu}. A run
took 1.8 to 6.4 hours (median 3.1). The sensitivity of these settings to the grid spacing
and to the Mach number was tested on one geometry of the cohort
(Section~\ref{sec:sensitivity}). On the A30 the lattice Boltzmann engine typically runs
35 to 70 times faster than on CPU, with the larger speed-ups in the cases that have enough
voxels to fill the GPU. For each geometry we recorded the airway calibre, the time-averaged
velocity and pressure and the turbulent kinetic energy, sampled along the centreline of every
branch and grouped by generation, together with the local Reynolds number. The centrelines
used for this sampling are those of the regularised geometries. Of their 3039 paths from the
trachea to a tip, 3032 end at an outlet, so at most 3032 of the 3151 outlets are reached by a
centreline path; the others contribute no centreline samples. The paths end at generation 6 in the median (5 to 9 between the
10th and 90th percentile); the seven paths that end at a tip without an outlet are kept in the
statistics. To assess the anatomical realism of
the automatically reconstructed geometries, the calibres were compared with two references,
neither of which enters any reported value: the Weibel cast of the human
lung~\cite{weibel1963}, whose tabulated diameters we use for generations 0--5, and the in vivo
thin-section CT measurements of Montaudon et al.~\cite{montaudon2007}. The latter measure the
same quantity on the same kind of image, so they test the segmentation like for like, both in
calibre and in the share of branches the CT finds at each generation. Because Montaudon et
al.\ report the area-equivalent diameter of a cross-section perpendicular to the airway axis,
the inscribed-sphere radius was also related to the area-equivalent radius on perpendicular
cross-sections of our own geometries before the two cohorts were compared.

\section{Results}

\subsection{Benchmark validation}

\begin{figure}[h!]
\centering
\includegraphics[width=0.92\textwidth]{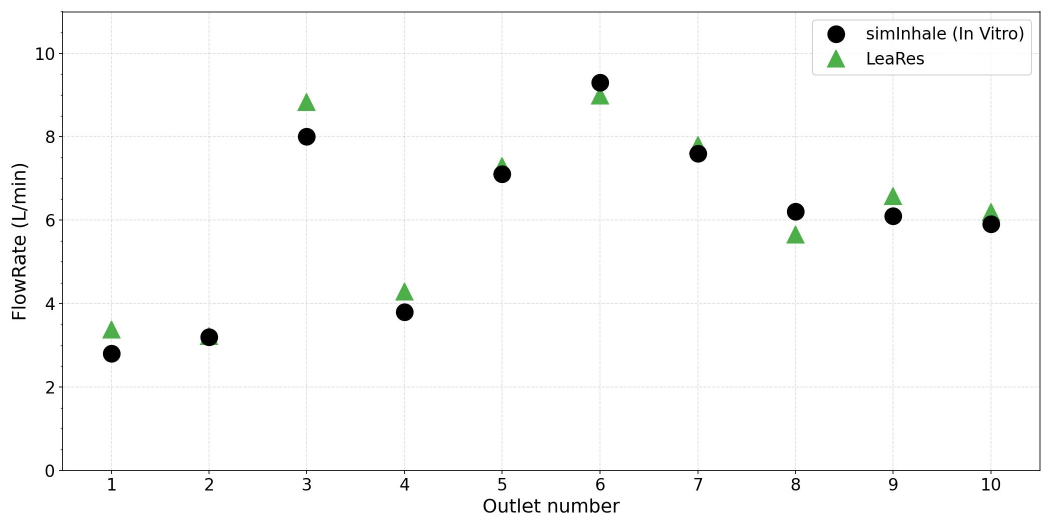}
\caption{Verification of the adaptive outlet boundary condition for the SimInhale benchmark.
Flow rate at each of the ten outlets from the LeaRes simulation compared with the
in vitro experimental values. After the adaptation interval the imposed outlet pressures
reproduce the measured per-outlet flow distribution.}
\label{fig:outflow}
\end{figure}

Figure~\ref{fig:outflow} verifies the adaptive outlet boundary condition: the flow rate
computed at each of the ten outlets (in silico) follows the in vitro experimental values:
read from the figure, the simulated flow is within about 10\% of the measured one at most
outlets and about 20\% above it at the smallest, outlet~1. This documents the boundary
treatment, which imposes the measured flow division, rather than an independent prediction,
and the residual mismatch is part of the uncertainty of the comparison that follows.

\begin{figure}[h!]
\centering
\includegraphics[width=0.5\textwidth]{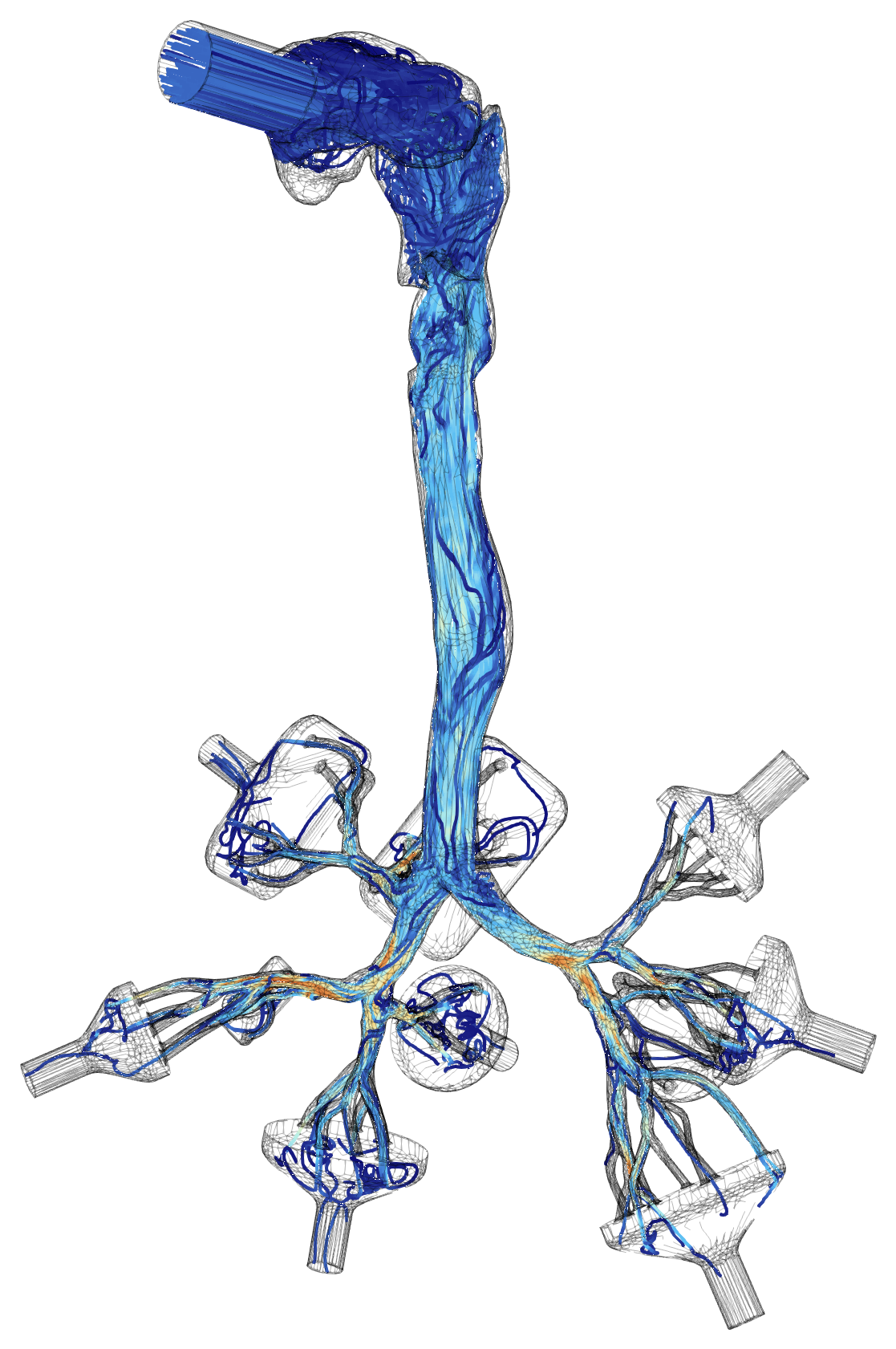}
\caption{Example of a CFD result from the LeaRes engine on the SimInhale benchmark geometry
at 30~litres per minute: streamlines of the inspiratory airflow coloured by velocity
magnitude. The laryngeal jet forms in the upper airway and disperses through the successive
bronchial generations. In this geometry the terminal bronchioles are grouped into ten
outlets.}
\label{fig:streamlines}
\end{figure}

Before the quantitative comparison, Figure~\ref{fig:streamlines} gives a qualitative overview
of a representative result produced by the engine on the SimInhale benchmark geometry at
30~litres per minute: streamlines of the inspiratory airflow, coloured by velocity magnitude,
that trace the laryngeal jet and its dispersion through the bronchial tree down to the
terminal outlets. Such field visualisations are generated for every case and conveyed to the
user through the same browser interface.

\begin{figure}[h!]
\centering
\includegraphics[width=0.78\textwidth]{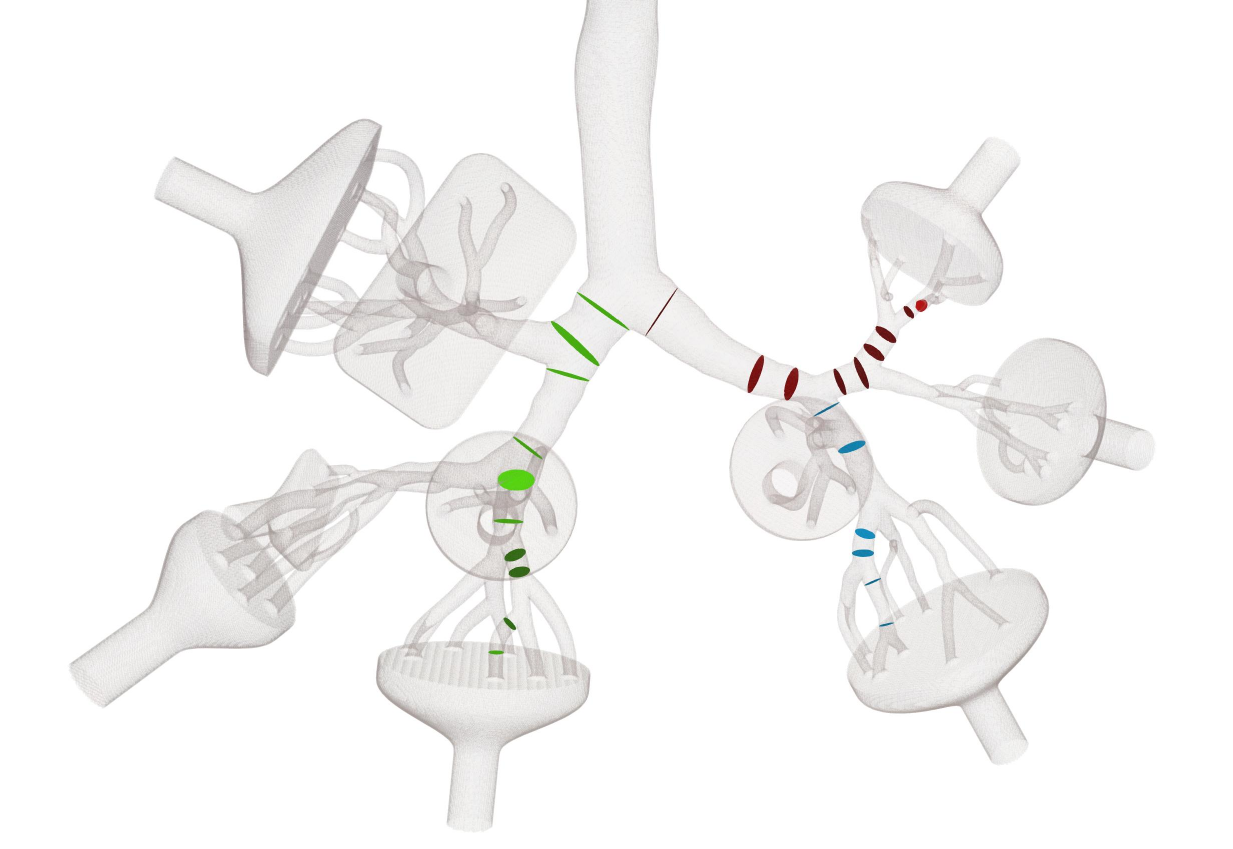}
\caption{The three measurement paths through the SimInhale geometry along which the velocity
of Figure~\ref{fig:velprof} is sampled, with the colour code used there: right lateral (red),
right deep (blue) and left branch (green). The coloured markers indicate the numbered
cross-sections (S1--S25) at which the mean velocity is reported. Paths and numbering follow
Spasov et al.~\cite{spasov2024}.}
\label{fig:paths}
\end{figure}

\begin{figure}[h!]
\centering
\includegraphics[width=0.92\textwidth]{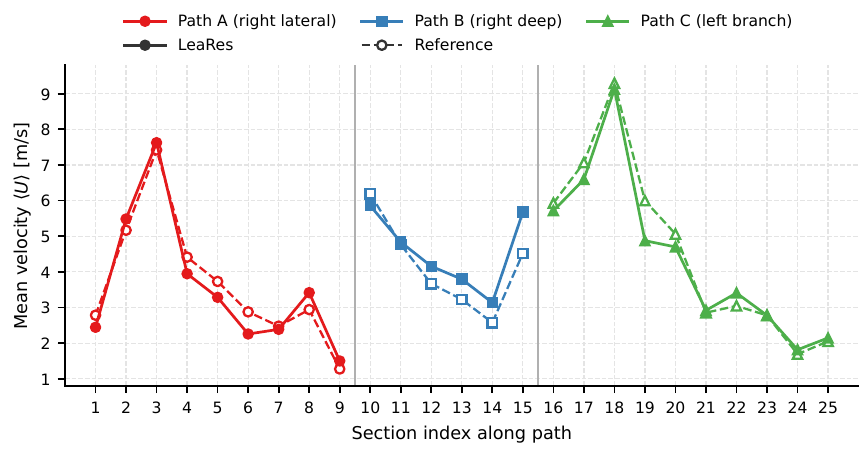}
\caption{Cross-code comparison on the SimInhale benchmark geometry. Mean air velocity at numbered
cross-sections (S1--S25) along three measurement paths (right lateral, right deep and left
branch): LeaRes (solid lines, filled markers) against the unsteady Reynolds-averaged solution
of Spasov et al.~\cite{spasov2024} (dashed lines, open markers; values read from their
Fig.~10b). The simulation reproduces the
velocity peaks and their downstream decay along each path.}
\label{fig:velprof}
\end{figure}

The quantitative, independent test of the flow field is sampled along three measurement paths
through the geometry, whose location and colour code are defined in
Figure~\ref{fig:paths}. Along these paths, Figure~\ref{fig:velprof} compares the mean air
velocity at the numbered cross-sections against the values computed by Spasov
et al.~\cite{spasov2024} with an unsteady Reynolds-averaged model on an 8.1-million-cell grid
(their Fig.~10b): the simulation follows them closely, including the velocity peaks and their
downstream decay along each path. The comparison is between two codes; no velocity
measurements enter it. These velocities are not constrained by the outlet boundary
condition, so their agreement is an independent test of the engine on a known airway geometry.

\begin{figure}[h!]
\centering
\includegraphics[width=0.98\textwidth]{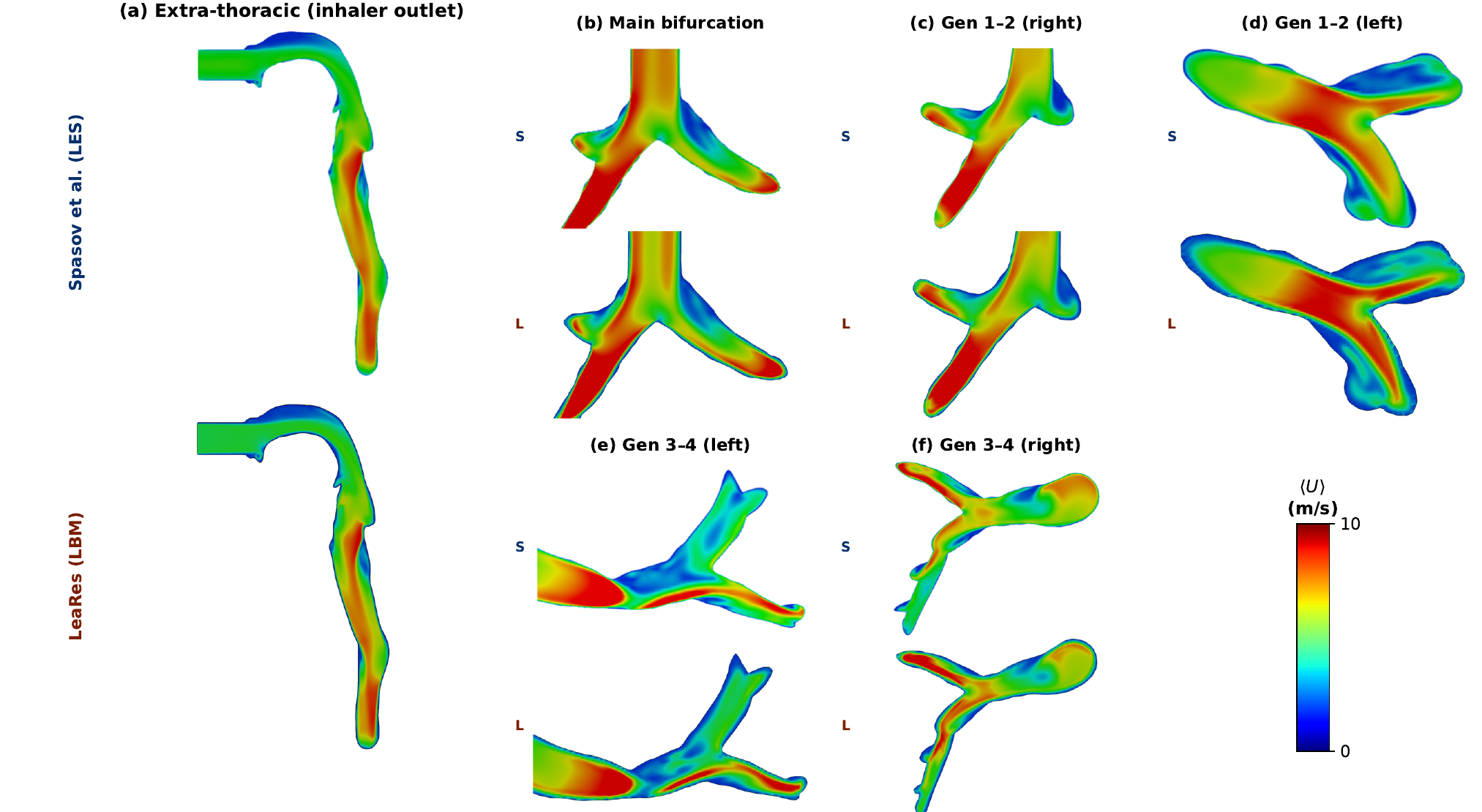}
\caption{Cross-code comparison of the time-averaged velocity magnitude $\langle U\rangle$ on
six SimInhale reference planes, from the extra-thoracic airway (a) to the segmental airways
(f). In every plane pair the upper image (S) is the unsteady Reynolds-averaged reference of Spasov
et al.~\cite{spasov2024} and the lower image (L) is the LeaRes simulation engine (this
work); plane (a) is shown enlarged on the left. Both correspond to an inspiratory flow of
approximately 60~litres per minute. Colour encodes velocity magnitude from 0 to about
10~m/s; in the published reference each plane is scaled to its local peak, so the comparison
concerns the spatial structure of the flow rather than its absolute level. The two
independent solvers reproduce the same flow organisation: laryngeal jet, asymmetric core
splitting at the main bifurcation, and progressive break-up through the lobar and segmental
branches.}
\label{fig:velcompare}
\end{figure}

A further check compared the spatial structure of the simulated flow against the same
study. Spasov et al.~\cite{spasov2024} reported
time-averaged velocity fields on a set of reference planes spanning the SimInhale geometry
from the extra-thoracic region to the distal generations. Figure~\ref{fig:velcompare} places
the LeaRes velocity fields on six of these planes alongside theirs. The two solvers, built
on entirely different numerical foundations (a lattice Boltzmann method on a Cartesian grid
here, an unstructured finite-volume solver, OpenFOAM~\cite{openfoam}, there), produce the same
qualitative flow organisation at every plane: the laryngeal jet and its impingement in the
extra-thoracic airway, the high-velocity core and its asymmetric splitting at the main
bifurcation, and the progressive break-up of that core through the lobar and segmental
branches. Beyond the line profiles of Figure~\ref{fig:velprof}, this agreement between codes
shows that the voxel discretisation reproduces the spatial structure of the flow as well as
its cross-sectional averages.

\subsection{Processing record of the cohort}
\label{sec:record}

\begin{table}[h!]
\centering
\caption{Processing record of the cohort.}
\label{tab:record}
\begin{tabularx}{\textwidth}{X@{\extracolsep{\fill}}r}
\toprule
CT scans submitted & 46 \\
Geometries accepted by the automatic checks & 45 \\
Reconstructions stopped by the automatic checks & 1 \\
Accepted geometries simulated and analysed in this paper & 45 \\
Simulated geometries with a per-case tracheal cut & 5 \\
Boundary surfaces assigned automatically & 45 inlets, 3151 outlets \\
Lattices repaired automatically after the connectivity check & 13 \\
Simulations completed (two flow rates) & 90 of 90 \\
GPU time & 283~h \\
\bottomrule
\end{tabularx}
\end{table}

Table~\ref{tab:record} follows the 46 scans through the pipeline, from submission to the
completed simulations. Of these, 45 gave a geometry that passed the checks. The reconstruction
that was stopped
comes from the scan with 2.0~mm slices, which was also reconstructed with a soft kernel. The
45 accepted geometries were all simulated and are the cohort of this paper.

Apart from the tracheal cut in five cases (Section~\ref{sec:segmentation}), no step was
adjusted by hand. The 45 inlets and the 3151 outlets, between 30 and 120 per case, were
identified and given their boundary conditions automatically, and all 90 simulations ran to
completion with the same settings, none of them diverging. The flow fields reported below were
computed on the stored geometries, which re-entered the pipeline at the regularisation stage.
One automatic repair was needed. A check on the lattice, which requires the fluid nodes to
form a single connected region, failed in 13 of the 45 cases: the voxeliser had left a plane
of wall nodes, one voxel thick, across a lumen. The plane was located and reopened
automatically and the check then passed. The defect was later traced to surface triangles of
zero area, two to twenty per surface, whose normal computed in single precision is arbitrary
and turns the triangle into a plane through the lumen in the distance query of the voxeliser;
such triangles are now excluded from that query.

\subsection{Population geometry and morphometry}
\label{sec:morphometry}

\begin{figure}[h!]
\centering
\includegraphics[width=0.98\textwidth]{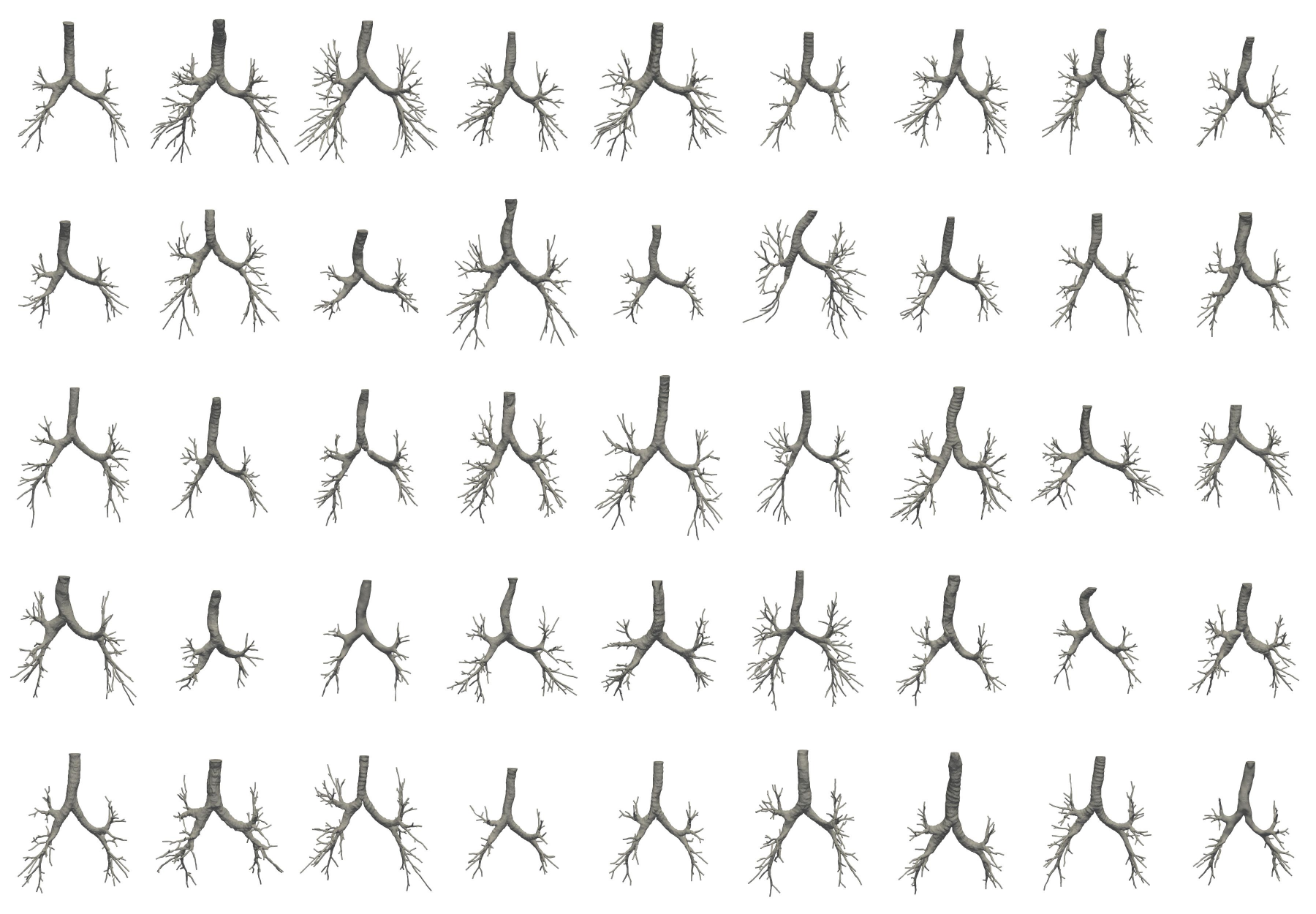}
\caption{The 45 patient-derived airway geometries reconstructed automatically from routine
clinical CT, after regularisation of the distal airways and at a common scale. Substantial
variation is evident in tracheal calibre, branching asymmetry and distal extent.}
\label{fig:cohort_geo}
\end{figure}

The 45 reconstructed geometries are shown together in Figure~\ref{fig:cohort_geo}. Tracheal
calibre, the asymmetry between the left and right main bronchi, and the depth to which distal
branches are resolved all vary from patient to patient. The scans were not selected, and the
reconstruction was automatic. The figure and Table~\ref{tab:morphometry} describe the
geometries as simulated, after the regularisation of Section~\ref{sec:regularisation}.

\begin{figure}[h!]
\centering
\includegraphics[width=\textwidth]{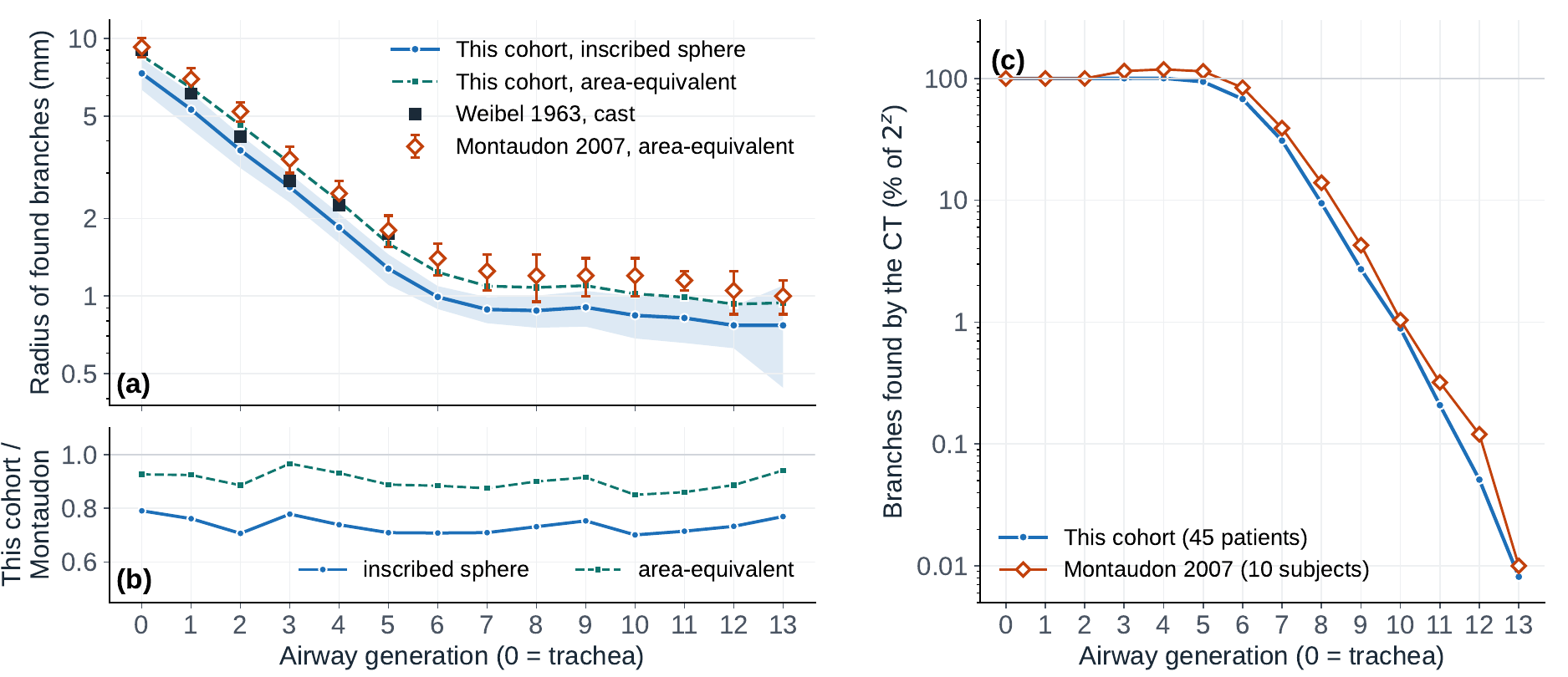}
\caption{Our CT-found airway calibres against the in vivo CT of Montaudon
et al.~\cite{montaudon2007} (ten healthy adults, table~3 of that study). Both cohorts are
averaged over the branches the CT finds only. (a) Radius per generation: this cohort as
inscribed-sphere radius (mean $\pm1$ standard deviation between 45 patients) and converted to
area-equivalent radius with the sphere-to-area ratio measured on the same cross-sections;
Montaudon et al., area-equivalent (mean $\pm1$ standard deviation between subjects); Weibel
cast, generations 0--5~\cite{weibel1963}. (b) Ratio
of this cohort to Montaudon et al.\ for both definitions. (c) Branches found by the CT as a
share of the dichotomous count $2^z$ at generation $z$; values above 100\% are counts above
the dichotomous number.}
\label{fig:montaudon}
\end{figure}

The summary morphometry of the cohort is reported in Table~\ref{tab:morphometry}. The
area-equivalent diameter of the tracheal inlet averaged 16.1~mm, with a standard deviation of
2.8~mm, and the inlet cross-sectional area 210~mm$^2$; both quantities spanned a wide range across the
cohort, consistent with the visual heterogeneity of Figure~\ref{fig:cohort_geo} and with the
known variability of human airway dimensions on CT~\cite{montaudon2007}. When the
per-generation calibres derived from the inscribed-sphere measurement were compared with the
Weibel cast~\cite{weibel1963}, whose tabulated diameters we use for generations 0--5 only, the
reconstructed radius decreased at the same rate: a mean factor of 0.71 per generation in the
cohort against 0.72 in the cast between the trachea and the fifth generation
(Figure~\ref{fig:montaudon}). The absolute cohort radius was smaller than that of the single adult
cast (7.3 against 9.0~mm at the trachea), as expected for a population reference that is not a
patient calibre. Beyond the fifth generation the CT no longer finds every branch: the
segmentation recovered all expected branches through generation~4, 94\% at generation~5, 68\%
at generation~6, 31\% at generation~7 and 9\% at generation~8. Averaged over the branches that
are found, the radius therefore levels off at 0.8--0.9~mm from the seventh generation onwards,
because only the widest distal branches are resolved; the in vivo CT measurements of Montaudon
et al.~\cite{montaudon2007} show the same plateau (Figure~\ref{fig:montaudon}). The plateau is a selection effect of the CT,
not anatomy. Re-segmenting the scans of four patients after averaging them to thicker slices (1.25 and
2~mm) removed distal branches rather than widening them, so a partial-volume correction of the
found calibres would act in the wrong direction and was not applied. All calibres reported
here are those of the branches the CT resolves: no distal branch was extrapolated. The flow
simulations run on the same trees cut at a diameter of 2~mm
(Section~\ref{sec:regularisation}). The cuts fall at generation 6 in the median, that is at the
depth where the share of branches found by the CT starts to collapse, so the simulated domain
is the part of the tree that the image samples best.

\begin{table}[h!]
\centering
\caption{Summary morphometry of the 45 airway geometries as simulated. Values are mean,
standard deviation (SD), range and standard error (SE). $D_{\mathrm{G0}}$ denotes the
area-equivalent diameter of the tracheal inlet and $n_{\mathrm{outlets}}$ the number of
outlets.}
\label{tab:morphometry}
\begin{tabularx}{\textwidth}{l@{\extracolsep{\fill}}rrrrr}
\toprule
\textbf{Parameter} & \textbf{Mean} & \textbf{SD} & \textbf{Min} & \textbf{Max} & \textbf{SE} \\
\midrule
$D_{\mathrm{G0}}$ (mm)            & 16.13  & 2.83  & 10.53 & 23.24  & 0.42 \\
Inlet area (mm$^2$)               & 210.40 & 73.83 & 87.15 & 424.16 & 11.01 \\
Longitudinal extent (mm)          & 198.85 & 22.03 & 154.12& 255.99 & 3.28 \\
Transverse extent (mm)            & 107.81 & 21.99 & 64.00 & 166.57 & 3.28 \\
$n_{\mathrm{outlets}}$            & 70.02  & 22.13 & 30.00 & 120.00 & 3.30 \\
\bottomrule
\end{tabularx}
\end{table}

Montaudon et al.~\cite{montaudon2007} measured the same quantity on the same kind of image, the
lumen calibre of the branches found by thin-section CT with the trachea as generation~0, so
their in vivo data allow a like-for-like check of our segmentations that the single Weibel
cast does not (Figure~\ref{fig:montaudon}). Their cohort comprised ten healthy adults, nine
of them men, scanned at full inspiration with 1-mm sections, and their lumen diameter is the
area-equivalent diameter of a cross-section perpendicular to the airway axis. Three features
agree. The radius of the found branches decreases at the same rate, by a mean factor of 0.71
per generation in our cohort and 0.72 in theirs between the trachea and the fifth generation.
Both curves level off from the seventh generation. And in both the levelling coincides with the
collapse of the share of branches the CT finds: 94, 68, 31 and 9\% of the dichotomous count at
generations 5 to 8 in our cohort, against 114, 84, 39 and 14\% in theirs (their counts exceed
the dichotomous number at generations 3 to 5). The plateau is therefore reproduced by an
independent segmentation of healthy subjects: it is a property of thin-section CT, not of our
pipeline, and our scans resolve slightly fewer distal branches than theirs.

The two cohorts differ in absolute calibre: our found-branch radius is 0.70 to 0.79 times
theirs at every generation from the trachea to the thirteenth. Most of this offset is a
difference of definition. Our calibre is the radius of the largest inscribed sphere, which
for a non-circular lumen is smaller than the area-equivalent radius; measured on 40\,747
perpendicular cross-sections of our 45 geometries, the inscribed radius is 0.81 times the
area-equivalent radius (median; 0.79 to 0.85 depending on generation). Converted to the same
definition, our calibres are 0.85 to 0.97 times those of Montaudon et al.\ (median 0.89). The
residual difference of about 10\% is not explained by our data; it is of the size that may be
expected between a clinical cohort and ten healthy, predominantly male volunteers at full
inspiration, but we did not test that.

\subsection{Population-scale aerodynamics}

\begin{figure}[h!]
\centering
\includegraphics[width=\textwidth]{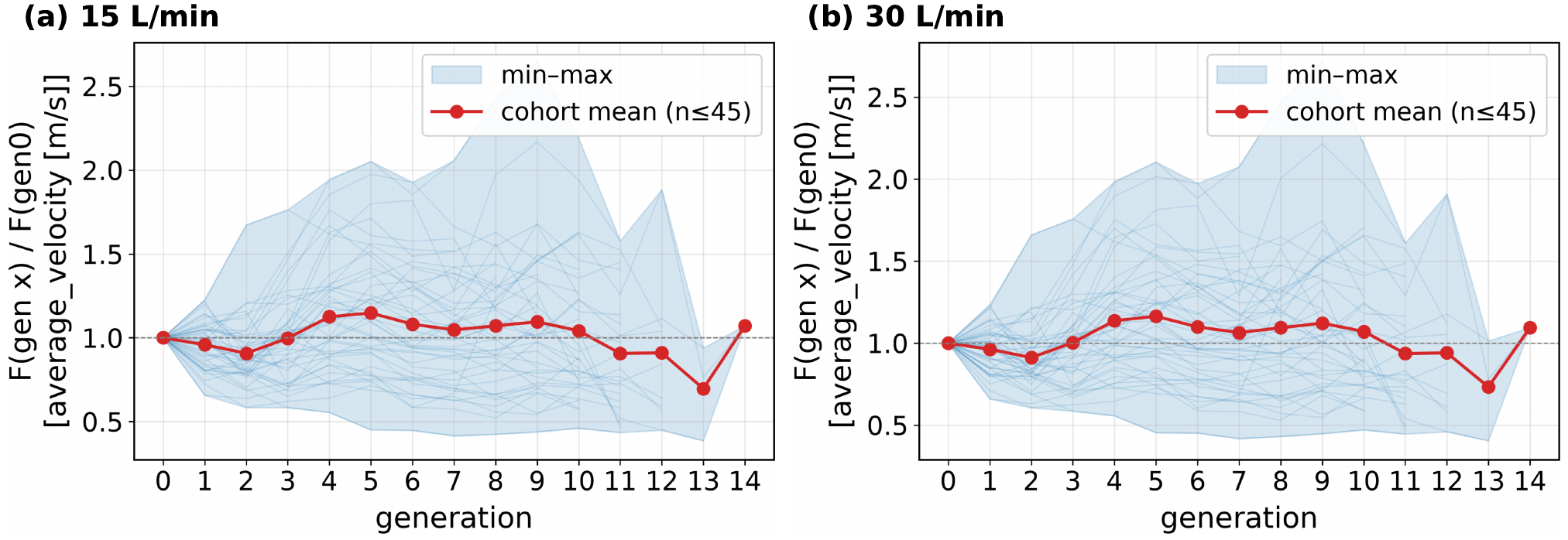}
\caption{Average velocity by airway generation across the 45-patient cohort, normalised to
the tracheal (generation-0) value, at (a) 15 and (b) 30~litres per minute. The red curve is
the cohort mean and the shaded band the patient-to-patient min--max range. The normalised
profiles are nearly identical at the two flow rates, indicating that the division of flow
along the tree is governed by geometry rather than flow rate. All 45 patients contribute
through the seventh generation; the number then decreases, to 36 at the tenth and to fewer
than ten from the twelfth.}
\label{fig:velgen}
\end{figure}

Because every patient went through the same pipeline, the same quantities can be compared
across all 45, at both flow rates. Figure~\ref{fig:velgen} shows the average velocity per
generation, normalised to its tracheal value. In the cohort mean the velocity stays within 15\%
of the tracheal value from the trachea to the tenth generation, and falls below it only in the
deepest generations, to which few patients contribute. The velocity does not decay along the
tree because the reconstructed tree does not widen as the anatomical one does: the CT finds
only part of the branches of each distal generation, every path ends at a calibre of 2~mm, and
the total cross-section of the outlets is 0.95 times that of the tracheal inlet in the median
patient (range 0.39 to 3.5). The band
between patients is wide: at the fifth generation the normalised velocity ranges from 0.45 to
2.1, so in some patients the flow is twice as fast as in the trachea where in others it has
slowed to less than half. The two flow rates give almost the same normalised profile, which
means that the pattern of flow division is set by the geometry and not by the flow rate.

\begin{figure}[h!]
\centering
\includegraphics[width=\textwidth]{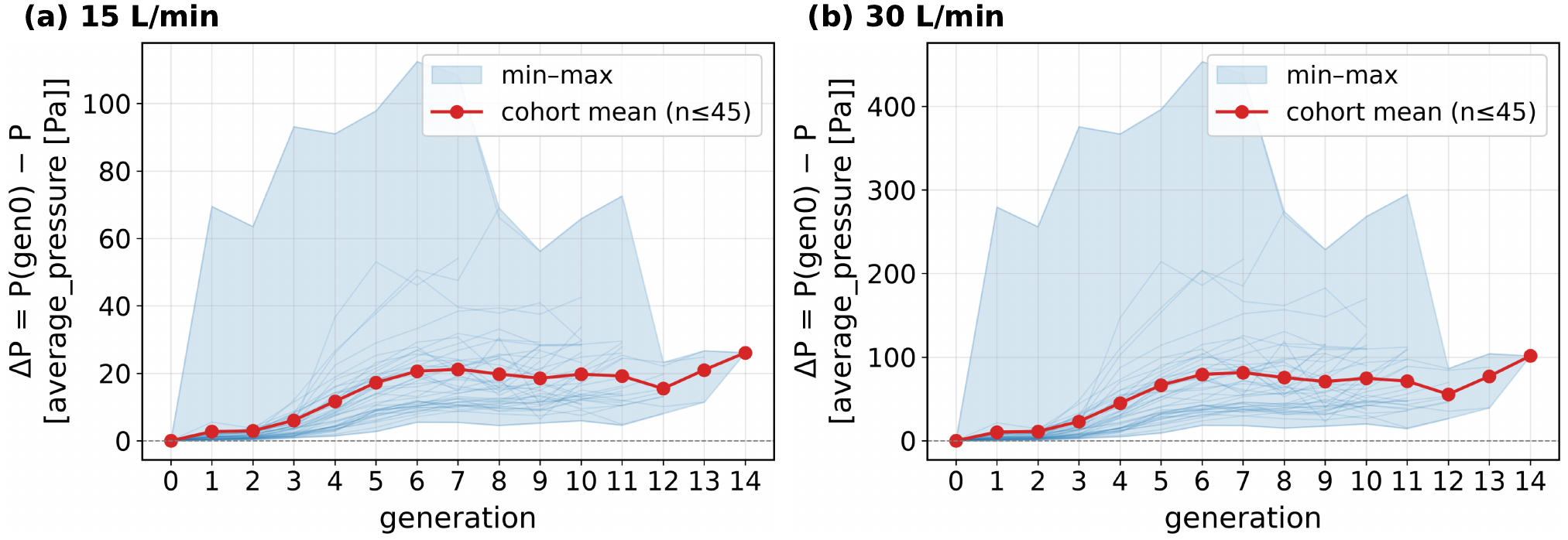}
\caption{Cumulative pressure drop $\Delta P = P_{\mathrm{G0}}-P$ by airway generation across
the 45-patient cohort at (a) 15 and (b) 30~litres per minute. The red curve is the cohort
mean and the shaded band the patient-to-patient min--max range. The mean rises through the
sixth generation and then levels off; the higher flow rate (b) gives larger drops with the
same overall shape. As in Figure~\ref{fig:velgen}, the number of contributing patients
decreases with generation.}
\label{fig:presgen}
\end{figure}

The cumulative pressure drop along the tree is shown per generation in
Figure~\ref{fig:presgen}. The cohort mean of this profile, in which the drop is measured from the mean
pressure along the tracheal centreline and averaged over the patients that have branches at
each generation, rises through the first six generations, to about 21~Pa at 15~litres per
minute and about 80~Pa at 30, and then stays level. Part of this
levelling is imposed by the boundary condition: all outlets are held at the same pressure, so
the drop to a termination is the same whether the branch ends at the fifth generation or at
the tenth. The plateau should therefore not be read as the distal airways being free of
resistance. The shape of the profile is the same at the two flow rates. Between patients the
spread is large. The drop between inlet and outlets is 25~Pa in the median patient at
15~litres per minute, with a range of 8.5 to 111~Pa, and 95~Pa at 30~litres per minute, with a
range of 28 to 449~Pa; these drops are measured from the inlet face, upstream of the tracheal
centreline, and so exceed the plateau of the profile. The pressure needed to drive the same
flow differs by a factor of 3.1 and 3.5 between the 10th and the 90th percentile patient at
the two flow rates, and by 13 and 16 between the extremes, which matters for any assessment of
airway resistance.

In clinical units, dividing each drop by the flow delivered through the trachea gives a
resistance of the reconstructed tree of 1.0~cmH$_2$O/(L/s) in the median patient at 15~litres
per minute (range 0.36 to 4.7) and of 1.9~cmH$_2$O/(L/s) at 30~litres per minute (range
0.60 to 9.5). For orientation, the airway resistance of healthy adults measured by body
plethysmography, at flows of about 0.5~L/s, is of the order of 1 to 2~cmH$_2$O/(L/s)~\cite{dubois1956},
and Ferris et al.~\cite{ferris1964} attribute about one third of it, during mouth breathing,
to the mouth, pharynx and larynx. The reconstructed tree has no upper airway and stops at a
calibre of 2~mm, so its resistance should be a fraction of the whole-airway value. It is not:
at 15~litres per minute the cohort median already equals the lower end of the whole-airway
range, and at 30~litres per minute, which is 0.5~L/s, it reaches the upper end. Ferris et al.\
also found the resistance of the lower airways nearly independent of flow up to 2~L/s, whereas
here it almost doubles between the two flow rates.

The main reason is in the domain and not in the patients. In the lung the total cross-section
of the airways grows at every generation, and most of the flow that enters a 2~mm airway has
reached it through many parallel paths. The reconstructed tree offers the flow fewer paths. It
has 30 to 120 outlets of 2~mm, where a dichotomous tree has 64 branches at the sixth
generation and 512 at the ninth, because the CT finds only part of the distal branches; and
with a uniform outlet pressure all the flow must leave through the outlets that exist. The
velocity therefore stays at the tracheal level down to the terminals
(Figure~\ref{fig:velgen}) instead of falling, and the losses, which at these Reynolds numbers
are largely inertial, grow almost with the square of the flow rate. Two further contributions
cannot be separated with the present data: the scans come from clinical practice and not from
healthy volunteers, and the simulated pressure drop carries the numerical uncertainty
quantified in Section~\ref{sec:sensitivity}. The absolute resistances are therefore those of
the truncated tree under a uniform outlet pressure, and should not be read as the airway
resistance of the patient. A physiological value needs a model of the airways beyond the
outlets, which sets how the flow divides among them. The ratios between patients, which are
computed at identical settings, are more robust than the level.

\begin{figure}[h!]
\centering
\includegraphics[width=\textwidth]{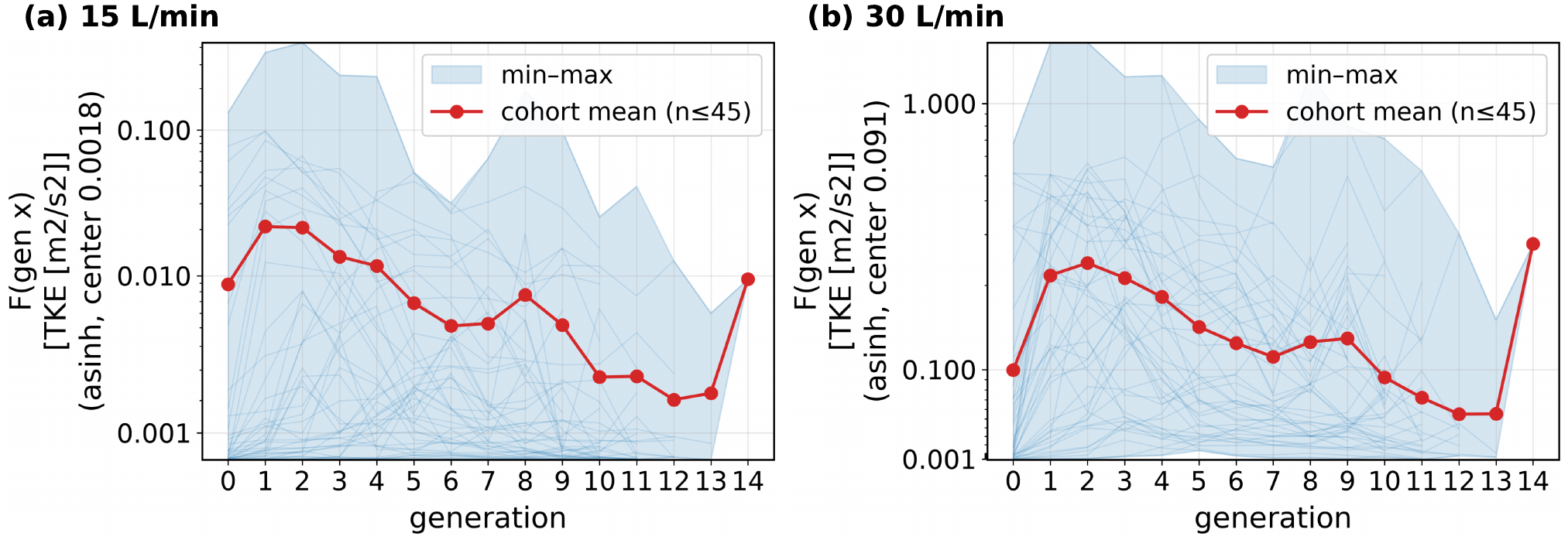}
\caption{Turbulent kinetic energy by airway generation across the 45-patient cohort at (a) 15
and (b) 30~litres per minute (note the asinh vertical scale). The red curve is the cohort
mean and the shaded band the patient-to-patient min--max range. Turbulent energy peaks at the
first and second generation and decreases distally. Raising the flow rate increases the turbulence
level by one to two orders of magnitude and keeps it high through the mid generations, where the
spread between the 10th and 90th percentile patient is about tenfold at 30~litres per minute.
As in Figure~\ref{fig:velgen}, the number of contributing patients decreases with
generation.}
\label{fig:tke}
\end{figure}

Turbulence develops on top of this mean flow. The turbulent kinetic energy is defined in the
usual way as $k=\tfrac{1}{2}\langle\mathbf{u}'\cdot\mathbf{u}'\rangle$, half the trace of the
covariance of the velocity fluctuation $\mathbf{u}'$, obtained by decomposing the resolved
velocity into its time-averaged and fluctuating parts, sampled along the centreline and
averaged per generation (Appendix~\ref{app:lbm}, Eqs.~(\ref{eq:reynoldsdec})--(\ref{eq:tke})).
Figure~\ref{fig:tke} shows the turbulent
kinetic energy as a function of airway generation for the whole cohort at both flow rates.
At both flow rates the mean profile rises through the first bifurcations, peaks at the
first and second generation, and decreases toward the distal airways. The two flow rates
differ in more than level. At 15~litres per minute the median patient carries almost no
turbulent energy: most airways remain nearly laminar, and the cohort mean, which in the first
generations is ten times the median or more, is set by a minority of patients whose geometry
already disturbs the flow. At
30~litres per minute the majority of patients develop fluctuations, the median rising by two
orders of magnitude at the main bifurcation, and the energy stays at about half of its
peak value through the sixth generation instead of decaying. That the turbulent energy remains
significant well beyond the proximal bifurcations, rather than dissipating immediately
downstream of the larynx, is consistent with the SimInhale-based analysis of Spasov
et al.~\cite{spasov2024}, who report that velocity fluctuations propagate into and continue to
contribute substantially to the total turbulent kinetic energy in the lower airway
generations. The spread between patients is large: at the exertional rate the turbulent energy at mid generations
(generations 4 to 6) varies by about an order of magnitude between the 10th and 90th
percentile patient, and at the resting rate, where some airways stay laminar and others do
not, by about two orders of magnitude, so that individuals with superficially similar
airways experience markedly different degrees of flow disturbance. A study built on a
single idealised geometry cannot show this variation.

\begin{figure}[h!]
\centering
\includegraphics[width=\textwidth]{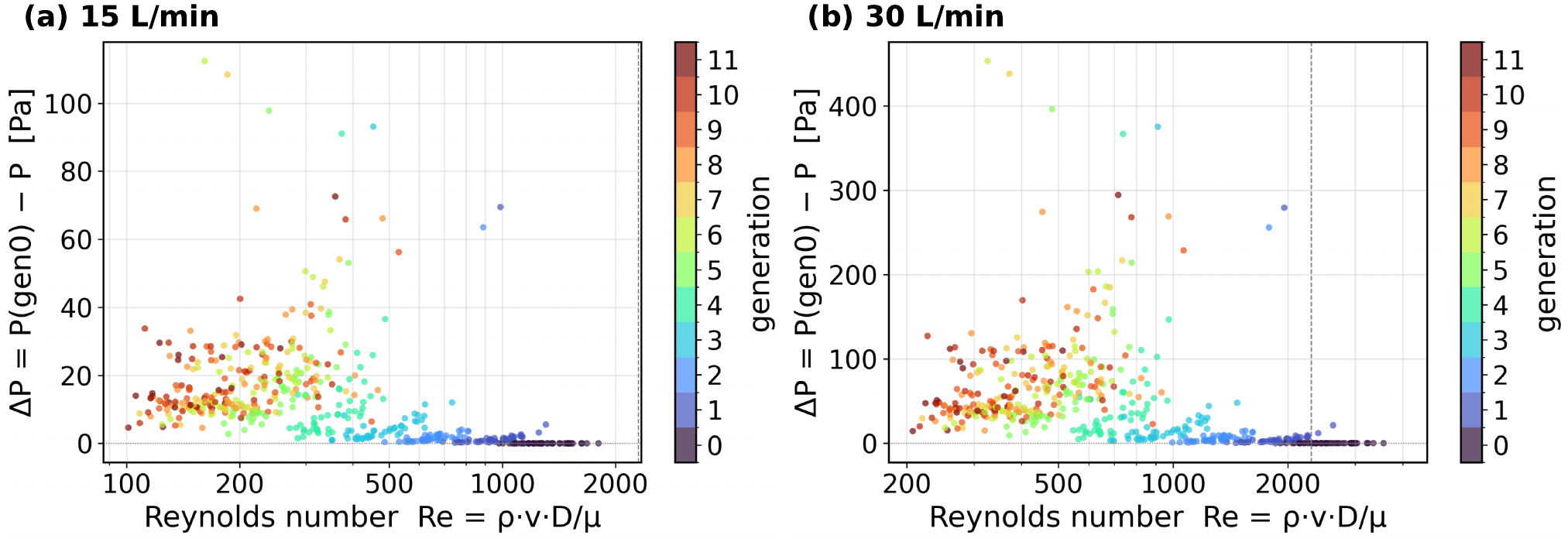}
\caption{Cumulative pressure drop against local Reynolds number across all 45 geometries at
(a) 15 and (b) 30~litres per minute, with one point per patient and generation, coloured by
generation. The dotted vertical line marks a Reynolds number of 2300. The generations order
along the Reynolds axis, and the scatter between patients grows from about the fourth
generation; at the higher flow rate (b) the points shift to higher Reynolds numbers and larger
pressure drops.}
\label{fig:pressure}
\end{figure}

Figure~\ref{fig:pressure} plots the same cumulative pressure drop against the local Reynolds
number, with one point per patient and generation, coloured by generation. The generations
separate along the Reynolds axis. The trachea lies at Reynolds numbers of about 900 to 1800 at 15~litres per minute and
1900 to 3600 at 30, the main bronchi somewhat lower, the mid generations at a
few hundred, and the deepest generations at 100 to 150 at the lower flow rate and 200 to 300
at the higher. In the proximal airways the points lie
close together, with little pressure lost. From about the fourth generation they fan out, and
at Reynolds numbers of 100 to 400 the drop already accumulated ranges from a few pascals to
more than 100~Pa at the lower flow rate and to more than 400~Pa at the higher one. At 15~litres per
minute every point lies below a Reynolds number of 2300, the conventional threshold for
transition in a straight pipe; at 30~litres per minute the trachea exceeds it in most patients and the main bronchi in
some. By this measure the flow in the conducting airways is laminar to
transitional at both rates. This is consistent with Figure~\ref{fig:tke}: velocity fluctuations
are present, but they arise at the bifurcations and not from developed pipe turbulence. Where a
given airway sits in this range matters for the applications, because separation and secondary
flows at the bifurcations govern both where inhaled particles deposit and how much driving
pressure an inhaler or a ventilator must supply.

\begin{figure}[h!]
\centering
\includegraphics[width=\textwidth]{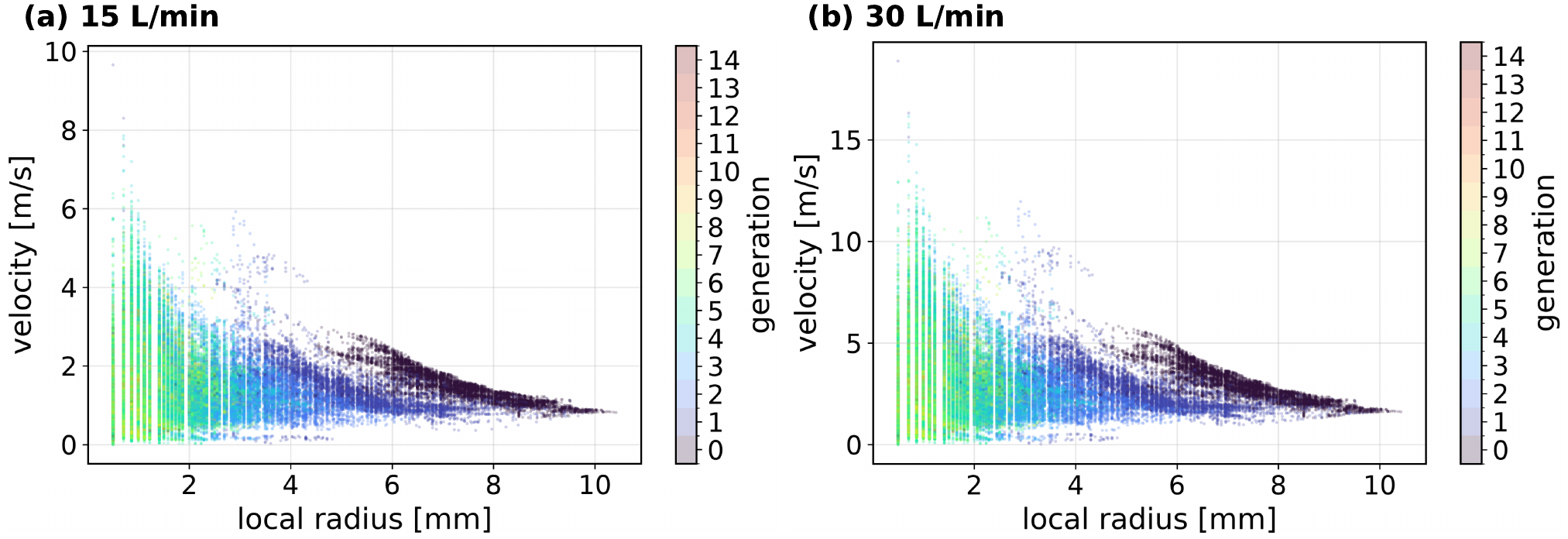}
\caption{Local velocity magnitude against local airway radius across all 45 geometries at
(a) 15 and (b) 30~litres per minute, one point per centreline sample, coloured by generation.
The velocities are tightly grouped in the trachea and spread out as the radius decreases; the
highest speeds occur at radii of 0.5 to 3~mm. Doubling the flow rate doubles the velocities
without changing this organisation.}
\label{fig:velrad}
\end{figure}

Figure~\ref{fig:velrad} plots the local velocity against the local radius for every centreline
sample of the cohort, coloured by generation. In the trachea, at radii of 7 to 10~mm, the
velocities at 15~litres per minute are grouped between 1 and 2~m/s. As the radius decreases
the spread widens, and the highest speeds, 5 to 10~m/s, occur in airways of 0.5 to 3~mm
radius. Stagnant air is absent: fewer than one sample in a thousand moves at less than
0.05~m/s, since after regularisation nearly every branch leads to an outlet. Doubling the flow rate
doubles the velocities, with peaks of 10 to 19~m/s, and leaves the shape of the envelope
unchanged.

\begin{figure}[h!]
\centering
\includegraphics[width=0.9\textwidth]{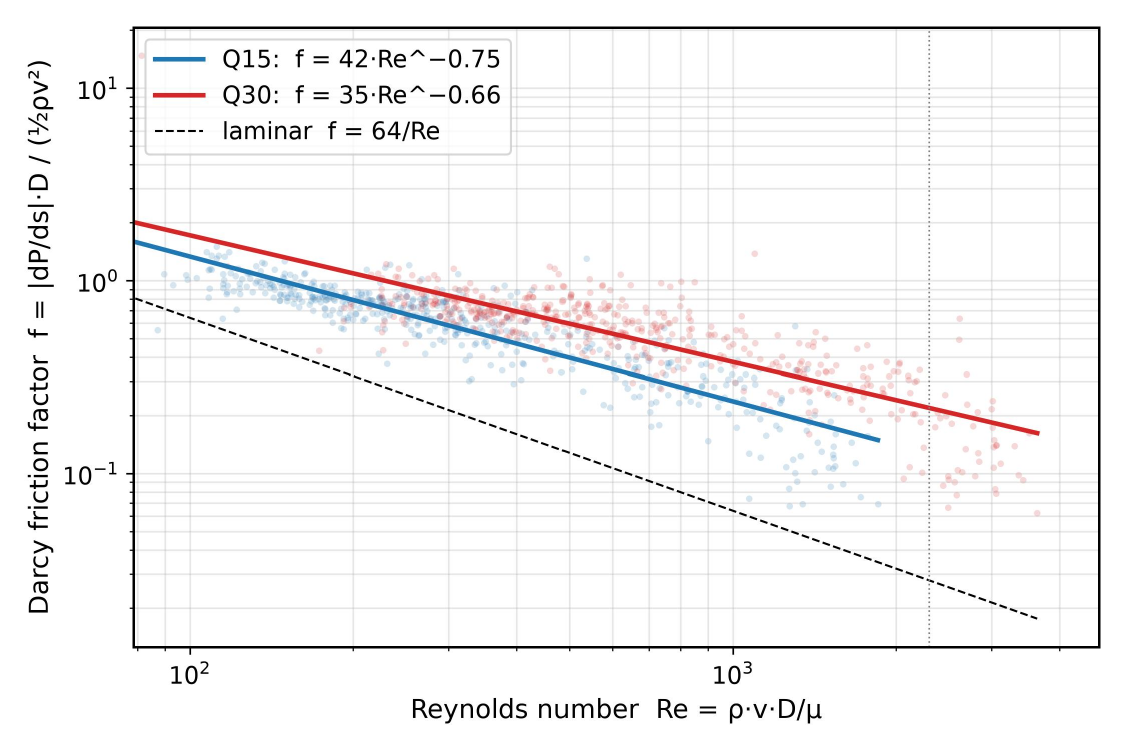}
\caption{Darcy friction factor against Reynolds number at the resting (15~litres per minute)
and exertional (30~litres per minute) flow rates, with the laminar Poiseuille law
$f=64/\mathrm{Re}$ shown for reference. Both conditions follow a power law
$f=C\,\mathrm{Re}^{\beta}$ ($f=42\,\mathrm{Re}^{-0.75}$ at 15~L/min and
$f=35\,\mathrm{Re}^{-0.66}$ at 30~L/min): both exponents are shallower than that of laminar
flow, and at equal Reynolds number the friction factor is 1.3 to 1.6 times higher at the
higher flow rate. Each point is the median over one generation of one patient (504 points at
each flow rate).}
\label{fig:friction}
\end{figure}

Figure~\ref{fig:friction} shows the Darcy friction factor against the Reynolds number at both
flow rates. Both are defined locally,
\begin{equation}
f = \left|\frac{\mathrm{d}P}{\mathrm{d}s}\right|\frac{D}{\tfrac{1}{2}\rho u^2},
\qquad
\mathrm{Re} = \frac{\rho\,u\,D}{\mu},
\end{equation}
with $\mathrm{d}P/\mathrm{d}s$ the pressure gradient along the centreline, $D$ the local
diameter, $u$ the local velocity, $\rho$ the density and $\mu$ the dynamic viscosity. Each
point is the median over one generation of one patient. At each flow rate the points follow a
power law, $f = C\,\mathrm{Re}^{\beta}$: $f=42\,\mathrm{Re}^{-0.75}$ at 15~litres per minute
and $f=35\,\mathrm{Re}^{-0.66}$ at 30~litres per minute, with a residual scatter of a factor
of 1.3 to 1.4 about each line. The exponent is shallower at the higher flow rate: the
difference is $0.09$, with a 95\% confidence interval of $0.07$ to $0.11$ (bootstrap over
patients). At equal Reynolds number the friction factor is higher at 30~litres per minute, by
a factor of 1.3 at $\mathrm{Re}=100$, 1.4 at $\mathrm{Re}=300$ (95\% confidence interval 1.36
to 1.50) and 1.6 at $\mathrm{Re}=1000$.

The friction factor falls with Reynolds number more slowly than in the laminar Poiseuille law
$f=64/\mathrm{Re}$ (exponent $-1$, shown for reference) and lies above it over the whole
range. The fitted value is 2.1 times the straight-pipe value at $\mathrm{Re}=100$ and 3.7
times at $\mathrm{Re}=1000$ at 15~litres per minute, and 2.7 and 5.9 times at 30~litres per
minute. The excess comes from losses that a straight tube does not have: bifurcations,
curvature and the developing flow at the entrance of each branch. This is the regime that
Pedley, Schroter and Sudlow described from measurements in models of airway
bifurcations~\cite{pedley1970}. In their analysis the dissipation in a branch exceeds the
Poiseuille value by a factor $Z=0.327\,(\mathrm{Re}\,D/L)^{1/2}$, with $L$ the length of the
branch, because the flow leaving a bifurcation rebuilds its boundary layer in every branch.
For the diameter-to-length ratio of about one third that is typical of the central airways,
this gives $Z=1.9$ at $\mathrm{Re}=100$ and $6.0$ at $\mathrm{Re}=1000$, and a friction factor
that falls as $\mathrm{Re}^{-1/2}$. Our fits lie on this estimate in level, 2.1 to 2.7 and 3.7
to 5.9, and between it and the Poiseuille law in slope; a median-slope (Theil--Sen) fit, which
is less sensitive to the ends of the range, gives $-0.67$ and $-0.56$. The agreement is with
an estimate built for an idealised symmetric tree at inspiration, and we take it as a check
of plausibility of the simulated losses, not as a validation. The power law is a description
of the whole range and not of every part of it: the local slope steepens toward $-1$ and
beyond above a Reynolds number of 1000, where the points are those of the trachea and main
bronchi, and flattens below 300 at the higher flow rate. No point lies below a Reynolds number
of 30 at either flow rate, since the regularised trees have no stagnant branches.

The two flow rates therefore do not collapse onto one curve, even though $f$ is already
normalised by the dynamic pressure $\tfrac{1}{2}\rho u^2$. A segment at a given Reynolds
number lies deeper in the tree at the higher flow rate, downstream of stronger bifurcation
jets, so its loss has an inertial part that scales with the square of the velocity and not
with $\mathrm{Re}$. The same inertial component appears in the total pressure drop between
trachea and outlets, which grows by a factor of 3.8 (cohort median, range 3.3--4.3) when the
flow rate doubles, against 2 for purely viscous and 4 for purely inertial losses.

In practice the pressure loss of a conducting airway can be estimated from its local Reynolds
number with a two-parameter law, without a full simulation. Such a reduced model is useful for
quick estimates, for example of the work of breathing or of the driving pressure an inhaler
must supply. Both parameters have to be taken at the breathing intensity of interest: neither
the prefactor nor the exponent transfers exactly across flow rates.

\subsection{Sensitivity to grid spacing and Mach number}
\label{sec:sensitivity}

The settings of the cohort were tested on one of its geometries, with a tracheal diameter of
17.9~mm and a tracheal Reynolds number of about 1100 at 15~litres per minute. The grid spacing
and the lattice Mach number were varied and everything else was left unchanged
(Table~\ref{tab:sensitivity}). This test was made on the geometry as segmented, before the
regularisation of the distal airways; the Mach number was then varied again on two
regularised geometries.

\begin{table}[h!]
\centering
\caption{Pressure drop between inlet and outlets at 15~litres per minute in one cohort
geometry, as segmented, for two grid spacings and two lattice Mach numbers. The last row is
the setting used for the cohort.}
\label{tab:sensitivity}
\begin{tabular}{ccc}
\toprule
\textbf{Grid spacing (mm)} & \textbf{Mach number} & \textbf{Pressure drop (Pa)} \\
\midrule
0.5  & 0.0125 & 122.5 \\
0.5  & 0.025  & 84.6 \\
0.25 & 0.0125 & 34.3 \\
0.25 & 0.025  & 29.0 \\
\bottomrule
\end{tabular}
\end{table}

Refining the grid from 0.5 to 0.25~mm lowered the pressure drop by a factor of 2.9 at a Mach
number of 0.025 and of 3.6 at 0.0125, and changed the velocity field by 50\% in root-mean-square
terms. On the 0.5~mm grid the distal terminations span four to eight cells, and that grid is
not usable for these geometries. At 0.25~mm, halving the Mach number raised the pressure drop
from 29.0 to 34.3~Pa, that is by 18\%, and changed the velocity field by 6.6\%; on the coarse
grid the same change was 45\% in pressure and 13\% in velocity. Refinement therefore reduces
the sensitivity to the Mach number by more than half without removing it. A uniform 0.125~mm
grid was run on one regularised geometry (Section~\ref{sec:multigrid}): it lowers the
pressure drop from 27.1 to 16.8~Pa, by 38\%, and the 99th percentile of the distal speed by
6 to 25\%, while the mean speed of every band of depth changes by 2 to 3\%, about as much as
the delivered flow. Convergence at 0.25~mm is therefore not reached in the distal branches,
which span the fewest cells, and the uniform grid overestimates their resistance. On this
evidence the absolute pressure drops reported here are upper estimates, by about 60\% of the
converged value on that geometry, and the distal velocity peaks are overestimated by up to
a third; the velocity in the trachea and main bronchi, and the mean velocity of every
generation, are resolved within a few per cent. A two-level lattice refined only in the
distal tree reproduces the uniform 0.125~mm result within 3\% in pressure drop at about half
its cost, and is the natural setting for future cohorts.
The comparisons between patients and between flow rates are made at identical settings, and
the threefold differences between the 10th and 90th percentile patients are outside this
uncertainty,
provided that the overestimate is similar in all geometries, which a single geometry
cannot establish.

The Mach number of 0.025 is that of the inlet. Where the tree narrows the velocity rises, and
the largest local Mach number of a run, which does not depend on the flow rate because the
inlet Mach number is fixed, is 0.14 in the median geometry and exceeds 0.2 in four. Two of
these four were run again at half the Mach number. The time-averaged pressure drop rose by
13\% at 15~litres per minute and by 16\% at 30 in both (from 24.8 to 28.0 and from 94.4 to
109.2~Pa in one, from 34.2 to 38.5 and from 133.6 to 154.3~Pa in the other), comparable to the 18\% found above on the
segmented geometry. We did not establish how much of this change is an effect of
compressibility on the pressure field and how much a change of the flow delivered through the
trachea. The values reported in this paper are those at the nominal Mach number.

The regularisation itself changes the result. The 45 geometries had first been simulated as
segmented, with the outlets placed on the distal tips. Against those runs, the pressure drop
of the regularised geometries is 1.15 times higher at 15~litres per minute and 1.18 times at
30 in the median patient, with an interquartile range of 1.0 to 1.4; it lies within 20\% in
24 of the 45 patients, and the extremes are 0.7 and 5.4. The largest increases are in
geometries left with few outlets, where the total outlet cross-section is about half that
of the tracheal inlet or less. The treatment of the distal end is thus a modelling choice whose
effect on the pressure drop is comparable to the sensitivity to the Mach number in the typical
patient and larger in some.

\subsection{Single-resolution and multi-resolution lattices}
\label{sec:multigrid}

\begin{figure}[p]
\centering
\includegraphics[width=\textwidth,height=0.72\textheight,keepaspectratio]{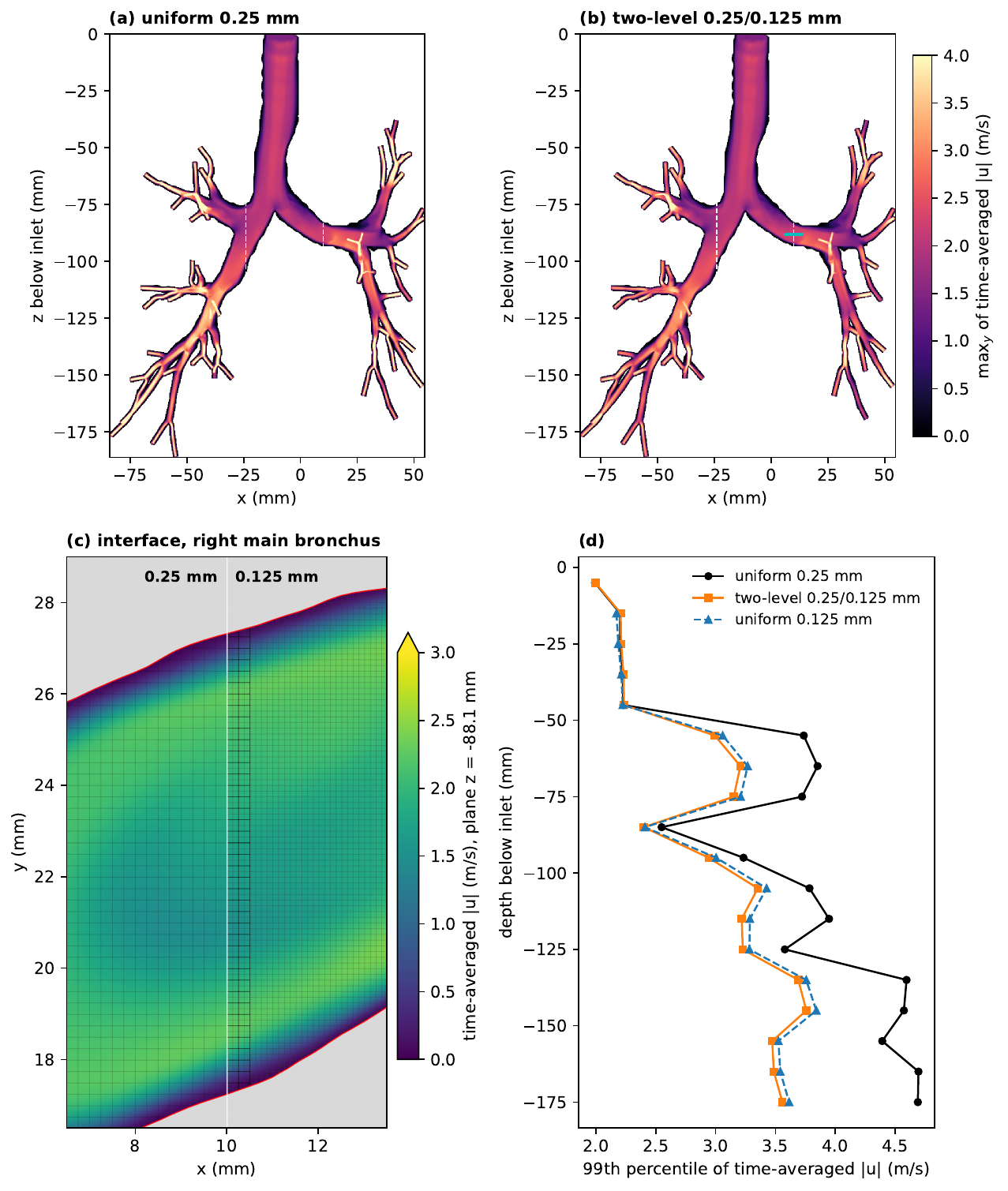}
\caption{One geometry of the cohort on the uniform 0.25~mm lattice, on the two-level lattice
(0.125~mm in the boxes beyond the dashed lines, 0.25~mm between them) and on the uniform
0.125~mm lattice. (a), (b) Largest time-averaged speed along $y$, projected on the $x$--$z$
plane, compared on the nodes of the uniform 0.25~mm lattice; the cyan segment in (b) marks the
plane of (c). (c) Render of the two-level lattice where the right main bronchus crosses the
interface ($x = 10$~mm, white line), on a plane of constant $z$: the cells of both levels are
cut by the plane and coloured by the time-averaged speed interpolated from their nodes; the
coarse cells of the overlap strip are drawn as outlines over the fine ones. Field and cells are
clipped at the reconstructed airway wall (red line), so the cell staircase the solver uses in
these runs, as in the cohort, is not shown. (d) 99th percentile of the time-averaged
speed in 10~mm bands of depth below the inlet, for the three lattices.}
\label{fig:multigrid_velocity}
\end{figure}

One geometry of the cohort was run on three lattices at 15~litres per minute with the settings
of the cohort: the uniform 0.25~mm lattice of the cohort, a uniform lattice twice as fine, at
0.125~mm, and a two-level lattice that keeps 0.25~mm in the trachea, the carina and the first
part of the main bronchi and uses 0.125~mm in the rest of the tree. The fine level covers two
boxes, one on each side of the carina, whose faces cross the main bronchi where their lumen
is about 10~mm wide, that is 40 coarse cells; the solver requires at least 15
(Figure~\ref{fig:multigrid_velocity}c). The inlet is on the coarse level and is discretised
exactly as in the uniform 0.25~mm run, while all 51 outlets are on the fine level, so that
the regularised terminal branches, about 2~mm wide, are crossed by 16 nodes instead of 8. The
uniform lattices have 1.97 and 15.8~million fluid nodes, the two-level one 1.24~million
coarse and 6.0~million fine.

The uniform 0.125~mm lattice is the reference. On it the pressure drop is 16.8~Pa; on the
two-level lattice it is 16.2~Pa, 3\% lower, and on the uniform 0.25~mm lattice 27.1~Pa, 62\%
higher. The division of the flow among the outlets follows the same pattern: the shares of the
two-level run differ from those of the reference by 0.3\% in the median outlet and by at most
0.9\%, those of the 0.25~mm run by 9\% in the median outlet and by up to 25\%. In all three
runs the outlets return the inlet flow within 0.5\%. The flow delivered at the inlet is
15.15~litres per minute on the uniform 0.25~mm lattice, 15.25 on the two-level one and 15.57
on the uniform 0.125~mm one, whose inlet is itself discretised twice as finely; the mean
speeds of the 0.125~mm run are higher by a similar 2 to 3\% throughout the tree.

The time-averaged velocity fields were compared on the nodes of the 0.25~mm lattice, a finer
field being averaged over its nodes within each 0.25~mm cell (Figure~\ref{fig:multigrid_velocity}).
In the trachea and the main bronchi, which the two-level run keeps on the coarse level, the
two-level and the uniform 0.25~mm fields differ by 1.5\% of their norm. In the distal tree the
0.25~mm lattice produces faster jets. The 99th percentile of the speed in the fine boxes is
4.2 to 4.3~m/s on the 0.25~mm lattice and 3.4 to 3.5~m/s on the other two, and in every 10~mm
band of depth below 50~mm the two-level percentile lies within 2.2\% of the reference one,
while the 0.25~mm one is higher by 6 to 33\% (Figure~\ref{fig:multigrid_velocity}d). The
largest speed is 7.3 to 8.0~m/s on the 0.25~mm lattice and 5.0 to 5.7~m/s on the other two.
Over the whole tree the two-level field differs from the reference by 8.5\% of its norm,
most of which is the difference of delivered flow noted above.

The distal branches, about 2~mm wide at the outlets, are crossed by 8 nodes on the 0.25~mm
lattice, and the faster jets and higher resistance found there are consistent with an
under-resolved lumen whose effective width is narrowed by the discretised wall. Refining only
the distal tree recovers the pressure drop and the division of flow of the uniformly refined
lattice within 3\% and 1\%.

On one NVIDIA A30 the uniform 0.25~mm run took 7.0~hours, the two-level run 12.4~hours and
the uniform 0.125~mm run 22.5~hours, each after about 3.7~hours of voxelisation with a peak
memory of 43~GB. Refining only the distal tree thus gives the result of the uniformly refined
lattice with 46\% of its fluid nodes and 55\% of its computing time.

\section{Discussion}

This study shows that patient-specific airway flow simulation, a specialist procedure, can be
run on a whole cohort with little expert time. On the SimInhale benchmark the flow engine
agreed with a published unsteady Reynolds-averaged solution along three paths and on six
planes. Run in batch on 46 clinical scans, the pipeline accepted 45 reconstructions, all
simulated and analysed here, whose calibres follow the Weibel cast through the fifth
generation and lose branches with depth as independent in vivo CT does. The simulations at the
two flow rates took 283~GPU-hours; expert time went into five tracheal cuts and into reviewing
what the checks had flagged, where a conventional workflow spends it on every stage of every
case.

The gain comes from automating every stage, not from the solver. Accurate airway flow
simulation was established long ago~\cite{lin2007,choi2009,nowak2003}; the barrier to clinical
use was the expert labour in each stage. Voxelising a branched tree is automatic where
body-fitted meshing is not, and automatic zoning removes the tagging of some seventy boundary
surfaces per case, so throughput is limited by computation, which is elastic, more than by
human time. The automation also has limits. The checks stop a reconstruction that is not a
tree but do not test the calibre or branch count of one that passes, and they should.

The segmentation sets what can be simulated. The network, trained on a public benchmark and
applied unchanged to other scanners and protocols, agrees with the in vivo measurements of
Montaudon et al.~\cite{montaudon2007} in the rate at which calibre decreases (0.71 against
0.72 per generation) and, once the two definitions of calibre are reconciled, in calibre to
within about 10\%; it finds a somewhat smaller share of distal branches (68\% against 84\% of
the dichotomous count at the sixth generation, 31\% against 39\% at the seventh). Although
the two cohorts were imaged differently, ours with 0.625 to 1.5~mm slices from routine scans
and theirs with 1-mm sections of healthy volunteers at full inspiration, both stop at the same
place: the calibre of the branches found levels off at about 2~mm (2.2~mm area-equivalent here,
2.4~mm there) and the share found collapses from the sixth generation. Thicker slices removed
distal branches in our own scans, so the limit belongs to the imaging, not to the network. A
CT-based model thus describes the central airways completely to about the fifth generation
and, beyond, a sample biased toward the widest branches. This is why every path is cut at
2~mm: the domain ends where the information ends, at outlets of known shape rather than at
tips set by image noise. The price is paid at the outlets. Flow that in the lung spreads over
hundreds of parallel airways leaves here through 30 to 120 at uniform pressure, which keeps
the velocity high down to the terminals and makes the resistance of the truncated tree exceed
plethysmographic whole-airway values~\cite{dubois1956,ferris1964}. Local losses are less
affected: the friction factor of the simulated branches, two to six times the Poiseuille value
for Reynolds numbers of 100 to 1000, matches the level Pedley and co-workers derived from
branching models~\cite{pedley1970}. The losses per branch are therefore plausible, while the
total pressure drop is conditioned by the outlet model, which should be replaced, for example
by outflow conditions that set the pressure--flow relation of each
outlet~\cite{vignonclementel2006}, before absolute resistances are compared with clinical
measurements.

Once simulation is not rationed by expert time, population properties become visible: an
order-of-magnitude spread in mid-generation turbulent energy and a threefold spread in pressure
drop between the 10th and 90th percentile patients, which a single idealised geometry cannot
express. Patients with similar tracheal calibre can show very different flow disturbance;
whether this relates to where disease localises, or to how a device designed on idealised
anatomy performs, is not tested here. The same capability could support the pulmonological
assessment of individual patients, the longitudinal study of airway aerodynamics in disease
and the assessment of inhaled therapies against anatomical variability; these applications
are not evaluated here.

The cohort is also the kind of dataset on which a learned surrogate would be trained: graph
networks return approximate fields in seconds for flows on meshes~\cite{pfaff2021} and for
haemodynamics in patient arteries~\cite{suk2024}, but need many geometries solved with
identical settings. One geometry at one flow rate took 3.1~GPU-hours in the median and no expert
time once the tracheal cut was set. Pressure and velocity respond differently to the flow
rate: on identical grid nodes the time-averaged pressure field at 30~litres per minute is
almost a rescaled copy of the field at 15 (correlation 0.999 in the median patient, 0.997 in
the worst; pressure coefficient $\Delta P/(\rho U^2)$ changing by $-6\%$ in the median,
$-19\%$ to $+7\%$ across the cohort), whereas the time-averaged velocity divided by the inlet
velocity differs by 16\% of its norm in the median patient (11 to 24\%) and the instantaneous
field by 21\% (11 to 42\%). A second flow rate thus adds little on pressure and much on
velocity. At a fixed flow rate the tracheal Reynolds number is inversely proportional to the
tracheal diameter, so Reynolds number and size can be separated only with several flow rates
per geometry; the two used here cover 940 to 1780 and 1890 to 3560, bands that do not overlap.
Forty-five geometries are few for learning a three-dimensional field, and a network trained on
them would inherit their numerical uncertainty, chiefly the overestimate of the distal pressure
drop on the 0.25~mm grid (Section~\ref{sec:sensitivity}); what the pipeline lowers is the price
of enlarging the set.

The study has limitations. The cohort used a plain voxel wall at a uniform spacing of
0.25~mm, so the trachea spans 58 cells and the terminal branches only eight: on one geometry,
refining to 0.125~mm lowered the pressure drop by 38\% (Section~\ref{sec:multigrid}), so the
absolute pressure drops of the cohort are upper estimates; whether the overestimate is the
same in every patient, which would leave comparisons between patients unaffected, was not
tested. The local Mach number exceeds 0.2 in four geometries, where halving it changed the
pressure drop by 13 to 16\%. A uniform grid is not a constraint of the method: a two-level
lattice refined only in the distal tree matches the uniformly refined one
(Section~\ref{sec:multigrid}). The tree is cut at 2~mm, so the smaller conducting airways are
not simulated, and the result depends on the treatment of the distal end
(Section~\ref{sec:sensitivity}). All outlets were held at the same pressure, because
per-outlet flows are unknown in patients, which ignores the resistance and compliance beyond
the segmented tree; applications that depend on the distribution of ventilation would need a
model of that distal part. The flow rate was constant, so the breathing cycle is not
represented; the walls were rigid and secretions were absent. The upper airway was not
included: the inlet is a uniform profile at the tracheal cut, so the laryngeal jet, which
shapes tracheal turbulence~\cite{lin2007}, is absent, and the turbulent kinetic energy of the
trachea and main bronchi should be read with this in mind. No subgrid model was used, the
entropic collision adds dissipation where the flow is under-resolved, and the turbulent
kinetic energy was not tested for grid dependence. The segmentation was checked against
published morphometry but not against manual segmentations of this cohort, and the
sensitivity to grid spacing, Mach number and regularisation was tested on one or two
geometries. These limitations concern the physical model, not the way the simulation is
operated, and each can be addressed within the same framework. Aerosol deposition is the
question most directly served by airway simulation; we are applying the same pipeline to
particle deposition across a patient population and will report it in a companion study.

\section{Conclusion}

Patient-specific airway flow simulation no longer has to be a case-by-case expert procedure.
When every stage, from the CT scan to the report, is automated and checked, simulation can be
run on whole patient populations rather than on single exemplary cases. Doing so reveals a
variability in airway aerodynamics between patients that one idealised geometry cannot
represent, and it turns the remaining physical approximations into problems that can be
addressed within the same automated framework.

\section*{Code, data and platform availability}

The airway geometries were reconstructed from routine clinical chest CT; the imaging data are
not publicly available. The SimInhale geometry and its measured outlet flow rates are those of the
community benchmark~\cite{koullapis2018,lizal2015}; the reference velocities are those
published by Spasov et al.~\cite{spasov2024}. The per-case morphometric and aerodynamic
data behind the figures, and the scripts that generate them, are available from the authors on
reasonable request. The flow solver and the LeaRes platform are proprietary software of MedLea
Srl and their source code cannot be released.

A running instance of the LeaRes platform, through which the pipeline described here can be
exercised interactively in an ordinary web browser, is available at
\url{https://leares.net}. The analyses reported here correspond to compact natural-language instructions. Representative
examples, each a different traversal of the modular pipeline of Section~\ref{sec:modular},
are:
\begin{itemize}
\item \emph{Full analysis}: ``Segment the airways of this patient and simulate inspiratory
flow at 15 and 30 litres per minute, then report the pressure loss by generation.'' Runs
segmentation, surface reconstruction, zoning, discretisation, solution and reporting end to
end.
\item \emph{Re-simulation}: ``Re-run the flow for this geometry at 45 litres per minute.''
Re-enters at the simulation stage, reusing the existing segmentation and zoning.
\item \emph{Re-zoning}: ``Group the distal outlets by lobe and recompute the flow.''
Re-runs zoning, discretisation and solution on an unchanged segmentation.
\item \emph{Device study}: ``Insert a stent in the left main bronchus and compare the
pressure loss with and without it.'' Re-enters at discretisation with the modified geometry.
\item \emph{Cohort morphometry}: ``Segment every case in this cohort and tabulate the
tracheal calibre by generation.'' Runs the segmentation module alone across many patients,
with no flow solution.
\end{itemize}

\section*{Acknowledgements}

The simulations were performed on the AMELIA high-performance computing cluster of the
Istituto per le Applicazioni del Calcolo (CNR-IAC), Naples, whose NVIDIA A30 GPU resources
made the population-scale computations possible. We also gratefully acknowledge valuable
discussions with Marco Lauricella and Massimo Bernaschi (CNR-IAC).

This research did not receive any specific grant from funding agencies in the public,
commercial or not-for-profit sectors. No external study sponsor was involved in the study
design, in the collection, analysis and interpretation of the data, in the writing of the
manuscript, or in the decision to submit it for publication.

\section*{Ethics statement}

This is a retrospective study of anonymised chest CT scans acquired in routine clinical
practice. No patient was contacted and no data were collected for the purpose of the study;
in accordance with this design, formal ethical approval and informed consent were not required.

\section*{Conflicts of interest}

T.S., M.P.B. and S.M. are affiliated with MedLea Srl, which develops the LeaRes platform and the
flow solver described in this paper.

\appendix
\setcounter{equation}{0}
\renewcommand{\theequation}{\thesection.\arabic{equation}}

\section{The lattice Boltzmann flow solver}
\label{app:lbm}

The LeaRes flow engine evolves a set of discrete-velocity distribution functions
$f_i(\mathbf{x},t)$, the populations of fluid moving, at lattice node $\mathbf{x}$ and time
$t$, with one of a finite set of lattice velocities $\{\mathbf{c}_i\}_{i=0}^{Q-1}$ defined on a
regular Cartesian lattice. The three-dimensional D3Q19 stencil ($Q=19$) is used. The
populations advance through the lattice Boltzmann equation with a single-relaxation-time
(Bhatnagar--Gross--Krook) collision operator,
\begin{equation}
f_i(\mathbf{x}+\mathbf{c}_i\,\Delta t,\; t+\Delta t)
   = f_i(\mathbf{x},t) - \frac{\Delta t}{\tau}\,
     \bigl[f_i(\mathbf{x},t) - f_i^{\mathrm{eq}}(\mathbf{x},t)\bigr],
\label{eq:bgk}
\end{equation}
where $\tau$ is the relaxation time and the equilibrium distribution is the low-Mach
expansion of the Maxwell--Boltzmann distribution,
\begin{equation}
f_i^{\mathrm{eq}} = w_i\,\rho\left[
   1 + \frac{\mathbf{c}_i\cdot\mathbf{u}}{c_s^2}
     + \frac{(\mathbf{c}_i\cdot\mathbf{u})^2}{2c_s^4}
     - \frac{\mathbf{u}\cdot\mathbf{u}}{2c_s^2}\right],
\label{eq:feq}
\end{equation}
with $w_i$ the lattice weights and $c_s$ the lattice speed of sound
($c_s^2=\tfrac{1}{3}(\Delta x/\Delta t)^2$ for the standard lattice).

\paragraph{Entropic stabilisation.}
At the Reynolds numbers of the upper airways the relaxation time is close to its stability
limit, $\tau\to\Delta t/2$, and the plain BGK update can drive populations negative in
under-resolved regions. The engine therefore uses the entropic form of the collision
(entropic lattice Boltzmann method,
ELBM~\cite{karlin1999,boghosian2001,ansumali2002,succi2002,chikatamarla2006}). Writing the
non-equilibrium part as $\Delta_i=f_i^{\mathrm{eq}}-f_i$ and $\beta=\Delta t/(2\tau_0)$, with
$\tau_0$ the relaxation time that gives the molecular viscosity, the post-collision state is
\begin{equation}
f_i^{\ast}=f_i+\alpha\,\beta\,\Delta_i ,
\end{equation}
which is the BGK update of~(\ref{eq:bgk}) for $\alpha=2$. The factor $\alpha$ is set, node by node and
step by step, by requiring that the discrete Boltzmann $H$ function,
\begin{equation}
H(f)=\sum_i f_i\,\ln\!\frac{f_i}{w_i},
\end{equation}
take the same value at $f$ and at the mirror state $f+\alpha\Delta$,
\begin{equation}
H(f+\alpha\,\Delta)=H(f),
\end{equation}
whose non-trivial root is found by Newton--Raphson iteration started from
$\alpha=2$~\cite{tosi2007}. Near equilibrium the root is $\alpha=2$ to within the iteration
tolerance and the scheme is BGK; when the populations depart strongly from equilibrium the
root falls below 2, which lengthens the local relaxation time and adds dissipation locally. The
equivalent local relaxation time is $\tau=2\tau_0/\alpha$, so the effective viscosity
$c_s^2(2\tau_0/\alpha-\Delta t/2)$ never falls below the molecular value. The root is
accepted in $0<\alpha\le 2$; otherwise the node is updated with $\alpha=2$. The equilibrium
in the entropic step is the polynomial form~(\ref{eq:feq}), so the method acts as an entropic
stabiliser of the BGK scheme rather than as a solver with the exact entropic
equilibrium~\cite{ansumali2002,chikatamarla2006}.

\paragraph{Regularised collision.}
Before relaxation, the non-equilibrium part of the populations is projected onto the moments
that carry hydrodynamic information, the deviatoric momentum flux and the third-order term it
induces, and the populations are rebuilt from the equilibrium and this projection, in the
spirit of the regularised lattice Boltzmann method~\cite{latt2006}. The projection filters the
non-hydrodynamic modes of the D3Q19 lattice, which a single relaxation time does not control
and which are a common source of instability as $\tau$ approaches $\Delta t/2$. The projected
part is then relaxed with the local relaxation time of the entropic step.

\paragraph{Lattice units and relaxation time.}
The Mach number of the main text, 0.025, is defined on the mean inlet velocity $U_{\mathrm{in}}$:
that velocity is represented by the lattice velocity $u_{\mathrm{lat}}=\mathrm{Ma}\,c_s$, which,
with the grid spacing $\Delta x=0.25$~mm, fixes the time step
$\Delta t=u_{\mathrm{lat}}\Delta x/U_{\mathrm{in}}$. The viscosity of air,
$1.66\times10^{-5}$~m$^2$/s, then sets the relaxation time through $\nu=c_s^2(\tau_0-\Delta t/2)$.
Across the cohort $\Delta t$ ranged from 1.1 to 5.6~$\mu$s at 15~litres per minute and from 0.6
to 2.8~$\mu$s at 30, and $\tau_0/\Delta t-\tfrac12$ from $9.1\times10^{-4}$ to
$4.5\times10^{-3}$ (median $2.1\times10^{-3}$) at 15~litres per minute and from
$4.5\times10^{-4}$ to $2.2\times10^{-3}$ (median $1.0\times10^{-3}$) at 30. These values are
close to the stability limit of the BGK update, which is why the collision is stabilised as
described above.

\paragraph{Boundary conditions.}
The airway wall is a no-slip boundary imposed by half-way bounce-back on the voxel
staircase~\cite{ladd1994}: populations that would stream into a wall node are reflected back,
which places the wall half-way between the last fluid node and the first wall node. On a
curved wall represented by a staircase this condition is first-order accurate, and it contributes to
the grid dependence discussed in Section~\ref{sec:sensitivity}. The inlet and outlet
faces are imposed on boundary nodes with the equilibrium method~\cite{kruger2017}. At the
tracheal inlet the populations are set to the equilibrium of the prescribed uniform velocity,
with the density averaged over the inlet face. At each outlet they are set to the equilibrium
of the prescribed pressure, $p=c_s^2\rho$, with a velocity taken from the fluid adjacent to the
outlet face.

\paragraph{Statistical convergence.}
Every 200 time steps the solver records the flow through the inlet and through the outlets it
tracks, 2518 of the 3151 outlets of the cohort (16 to 99 per geometry). For
each run and each recorded outlet we compared the mean flow over the first and the second half
of the averaging window. The two halves differed by 0.4\% at the median outlet at
15~litres per minute and by 0.6\% at 30. Weighted by flow, the change over a whole geometry
was 0.8\% and 0.9\% in the median run and at most 2.4\%. Fewer than 3\% of the outlets changed
by more than 5\%; these are small outlets, carrying a median 0.6\% of the recorded flow of
their geometry. The outlet flows at the start of the window were within 0.5 to 0.7\% (median)
of their window means, so the start-up transient had decayed before averaging began.

\paragraph{Macroscopic fields.}
The hydrodynamic fields are recovered as velocity-space moments of the populations,
\begin{equation}
\rho(\mathbf{x},t)=\sum_i f_i,\qquad
\rho\,\mathbf{u}(\mathbf{x},t)=\sum_i \mathbf{c}_i\,f_i,
\end{equation}
so that the mass density $\rho$ and the velocity field $\mathbf{u}$ follow directly from the
zeroth and first moments of $f_i$.

\paragraph{Pressure and weak compressibility.}
The method is a \emph{weakly compressible} solver: rather than imposing
$\nabla\!\cdot\mathbf{u}=0$ through a pressure-Poisson equation, it advances $\rho$ explicitly
and closes the system with an isothermal, ideal-gas-like equation of state,
\begin{equation}
p(\mathbf{x},t)=c_s^2\,\rho(\mathbf{x},t).
\label{eq:eos}
\end{equation}
A Chapman--Enskog expansion shows that, in the limit of small Mach number
$\mathrm{Ma}=|\mathbf{u}|/c_s$, the scheme recovers the incompressible Navier--Stokes
equations with kinematic viscosity
\begin{equation}
\nu = c_s^2\left(\tau-\frac{\Delta t}{2}\right),
\end{equation}
and density (hence pressure) fluctuations of order $\mathrm{Ma}^2$. Operating at low Mach
number therefore yields an effectively incompressible solution while retaining the locality
and simplicity of the explicit update; the pressure is obtained algebraically from the density
through~(\ref{eq:eos}), and the pressure drop reported in the main text is
$\Delta P = p_{\mathrm{G0}}-p$, the difference between the tracheal (generation-0) value and
the local pressure.

\paragraph{Turbulent kinetic energy.}
Turbulence statistics are computed from the resolved velocity field over a time window $T$,
once the flow has reached a statistically steady state. Decomposing the velocity into its
time average and fluctuation,
\begin{equation}
\mathbf{u}(\mathbf{x},t)=\overline{\mathbf{u}}(\mathbf{x})+\mathbf{u}'(\mathbf{x},t),
\qquad
\overline{\mathbf{u}}=\frac{1}{T}\int_T \mathbf{u}\,\mathrm{d}t,
\label{eq:reynoldsdec}
\end{equation}
the (resolved) turbulent kinetic energy per unit mass is the trace of the
velocity-fluctuation covariance,
\begin{equation}
k(\mathbf{x})=\tfrac{1}{2}\,\bigl\langle \mathbf{u}'\!\cdot\mathbf{u}'\bigr\rangle
   =\tfrac{1}{2}\Bigl(\langle u_x'^2\rangle+\langle u_y'^2\rangle+\langle u_z'^2\rangle\Bigr),
\label{eq:tke}
\end{equation}
where $\langle\cdot\rangle$ denotes averaging over $T$. The per-generation TKE reported in the
main text is $k$ sampled along the airway centrelines and averaged over each generation.

\section{Adaptive outlet-pressure boundary condition}
\label{app:adapt}
\setcounter{equation}{0}

On the SimInhale benchmark the per-outlet flow rates are known from experiment, and the outlet
pressures are therefore not fixed in advance but found by a short adaptive procedure that drives
the simulated outlet flows onto their measured targets, in the spirit of the outflow boundary
conditions that set the pressure--flow relationship at each outlet to reproduce a prescribed
flow division~\cite{vignonclementel2006}. Over an initial adaptation interval the
solver repeatedly imposes the current outlet pressures $p_i$, advances the lattice Boltzmann
solution toward a quasi-steady state, measures the resulting per-outlet flows $Q_i$, and
corrects each pressure in proportion to its flow error,
\begin{equation}
p_i \leftarrow p_i - k\,\bigl(Q_i^{\mathrm{exp}}-Q_i\bigr),
\end{equation}
with a gain $k$ small enough to keep the update stable. Starting from a uniform-pressure guess,
whose outlet flows are scattered around the targets, the loop relaxes each flow toward its
measured value over the adaptation interval, after which the pressures are frozen and the
production window is run. The per-outlet match obtained on the benchmark, including its
residual mismatch, is the one reported in Figure~\ref{fig:outflow} of the main text. For the clinical geometries, where per-outlet experimental flows are not available, this
adaptation does not apply and a uniform outlet pressure is imposed instead.

\bibliographystyle{unsrt}
\bibliography{references}

\begin{thebibliography}{10}

\bibitem{lin2007}
C.-L. Lin, M.~H. Tawhai, G.~McLennan, and E.~A. Hoffman.
\newblock Characteristics of the turbulent laryngeal jet and its effect on
  airflow in the human intra-thoracic airways.
\newblock {\em Respiratory Physiology \& Neurobiology}, 157(2-3):295--309,
  2007.

\bibitem{choi2009}
J.~Choi, M.~H. Tawhai, E.~A. Hoffman, and C.-L. Lin.
\newblock On intra- and intersubject variabilities of airflow in the human
  lungs.
\newblock {\em Physics of Fluids}, 21(10):101901, 2009.

\bibitem{kleinstreuer2010}
C.~Kleinstreuer and Z.~Zhang.
\newblock Airflow and particle transport in the human respiratory system.
\newblock {\em Annual Review of Fluid Mechanics}, 42:301--334, 2010.

\bibitem{martonen2012}
T.~B. Martonen, J.~D. Schroeter, and D.~Hwang.
\newblock In silico respiratory tract models: advantages, limitations and
  necessity.
\newblock {\em Wiley Interdisciplinary Reviews: Systems Biology and Medicine},
  4(4):348--364, 2012.

\bibitem{nowak2003}
N.~Nowak, P.~P. Kakade, and A.~V. Annapragada.
\newblock Computational fluid dynamics simulation of airflow and aerosol
  deposition in human lungs.
\newblock {\em Annals of Biomedical Engineering}, 31(4):374--390, 2003.

\bibitem{koullapis2018}
P.~Koullapis, S.~C. Kassinos, J.~Muela, C.~Perez-Segarra, J.~Rigola,
  O.~Lehmkuhl, Y.~Cui, M.~Sommerfeld, J.~Elcner, M.~Jicha, I.~Saveljic,
  N.~Filipovic, F.~Lizal, and L.~Nicolaou.
\newblock Regional aerosol deposition in the human airways: The {SimInhale}
  benchmark case and a critical assessment of in silico methods.
\newblock {\em European Journal of Pharmaceutical Sciences}, 113:77--94, 2018.

\bibitem{lizal2015}
F.~Lizal, M.~Belka, J.~Adam, J.~Jedelsky, and M.~Jicha.
\newblock A method for in vitro regional aerosol deposition measurement in a
  model of the human tracheobronchial tree by the positron emission tomography.
\newblock {\em Proceedings of the Institution of Mechanical Engineers, Part H:
  Journal of Engineering in Medicine}, 229(10):750--757, 2015.

\bibitem{spasov2024}
G.~H. Spasov, R.~Rossi, A.~Vanossi, C.~Cottini, and A.~Benassi.
\newblock A critical analysis of the {CFD-DEM} simulation of pharmaceutical
  aerosols deposition in upper intra-thoracic airways: Considerations on air
  flow.
\newblock {\em Computers in Biology and Medicine}, 170:107948, 2024.

\bibitem{benzi1992}
R.~Benzi, S.~Succi, and M.~Vergassola.
\newblock The lattice {B}oltzmann equation: theory and applications.
\newblock {\em Physics Reports}, 222(3):145--197, 1992.

\bibitem{qian1992}
Y.~H. Qian, D.~d'Humi\`eres, and P.~Lallemand.
\newblock Lattice {BGK} models for {N}avier--{S}tokes equation.
\newblock {\em Europhysics Letters}, 17(6):479--484, 1992.

\bibitem{bernaschi2019}
M.~Bernaschi, S.~Melchionna, and S.~Succi.
\newblock Mesoscopic simulations at the physics-chemistry-biology interface.
\newblock {\em Reviews of Modern Physics}, 91(2):025004, 2019.

\bibitem{borthakur2021}
M.~P. Borthakur, S.~Succi, F.~Sterpone, F.~P\'erot, A.~Diko, and S.~Melchionna.
\newblock In-silico analysis of airflow dynamics and particle transport within
  a human nasal cavity.
\newblock {\em Journal of Computational Science}, 54:101411, 2021.

\bibitem{isensee2021}
F.~Isensee, P.~F. Jaeger, S.~A.~A. Kohl, J.~Petersen, and K.~H. Maier-Hein.
\newblock nn{U}-{N}et: a self-configuring method for deep learning-based
  biomedical image segmentation.
\newblock {\em Nature Methods}, 18(2):203--211, 2021.

\bibitem{renscientificagents2025}
S.~Ren, C.~Xie, P.~Jian, Z.~Ren, C.~Leng, and J.~Zhang.
\newblock Towards scientific intelligence: a survey of {LLM}-based scientific
  agents.
\newblock arXiv preprint arXiv:2503.24047, 2025.

\bibitem{scientificworkflows2025}
W.~Shin, R.~Souza, D.~Rosendo, F.~Suter, F.~Wang, P.~Balaprakash, and
  R.~Ferreira~da Silva.
\newblock The ({R})evolution of scientific workflows in the agentic {AI} era:
  towards autonomous science.
\newblock arXiv preprint arXiv:2509.09915, 2025.

\bibitem{metaopenfoam2024}
Y.~Chen, X.~Zhu, H.~Zhou, and Z.~Ren.
\newblock {MetaOpenFOAM}: an {LLM}-based multi-agent framework for {CFD}.
\newblock arXiv preprint arXiv:2407.21320, 2024.

\bibitem{foamagent2025}
L.~Yue, N.~Somasekharan, T.~Zhang, Y.~Cao, and S.~Pan.
\newblock {Foam-Agent}: an end-to-end composable multi-agent framework for
  automating {CFD} simulation in {OpenFOAM}.
\newblock arXiv preprint arXiv:2509.18178, 2025.

\bibitem{openfoamgpt2025}
S.~Pandey, R.~Xu, W.~Wang, and X.~Chu.
\newblock {OpenFOAMGPT}: a retrieval-augmented large language model ({LLM})
  agent for {OpenFOAM}-based computational fluid dynamics.
\newblock {\em Physics of Fluids}, 37(3):035120, 2025.

\bibitem{wu2025}
Q.~Wu, Y.~Wang, and Q.~Zhang.
\newblock Direction-aware convolution for airway tubular feature enhancement
  network.
\newblock {\em Medical Image Analysis}, page 103882, 2025.

\bibitem{zhang2023atm}
M.~Zhang, Y.~Wu, H.~Zhang, Y.~Qin, H.~Zheng, W.~Tang, et~al.
\newblock Multi-site, multi-domain airway tree modeling.
\newblock {\em Medical Image Analysis}, 90:102957, 2023.

\bibitem{weibel1963}
E.~R. Weibel.
\newblock {\em Morphometry of the Human Lung}.
\newblock Springer-Verlag, Berlin, Heidelberg, 1963.

\bibitem{montaudon2007}
M.~Montaudon, P.~Desbarats, P.~Berger, G.~de~Dietrich, R.~Marthan, and
  F.~Laurent.
\newblock Assessment of bronchial wall thickness and lumen diameter in human
  adults using multi-detector computed tomography.
\newblock {\em Journal of Anatomy}, 211(5):579--588, 2007.

\bibitem{karlin1999}
I.~V. Karlin, A.~Ferrante, and H.~C. {\"O}ttinger.
\newblock Perfect entropy functions of the lattice {B}oltzmann method.
\newblock {\em Europhysics Letters}, 47(2):182--188, 1999.

\bibitem{boghosian2001}
B.~M. Boghosian, J.~Yepez, P.~V. Coveney, and A.~Wager.
\newblock Entropic lattice {B}oltzmann methods.
\newblock {\em Proceedings of the Royal Society of London A},
  457(2007):717--766, 2001.

\bibitem{ansumali2002}
S.~Ansumali and I.~V. Karlin.
\newblock Single relaxation time model for entropic lattice {B}oltzmann
  methods.
\newblock {\em Physical Review E}, 65(5):056312, 2002.

\bibitem{succi2002}
S.~Succi, I.~V. Karlin, and H.~Chen.
\newblock Colloquium: Role of the {H} theorem in lattice {B}oltzmann
  hydrodynamic simulations.
\newblock {\em Reviews of Modern Physics}, 74(4):1203--1220, 2002.

\bibitem{chen1998}
H.~Chen, C.~Teixeira, and K.~Molvig.
\newblock Realization of fluid boundary conditions via discrete {B}oltzmann
  dynamics.
\newblock {\em International Journal of Modern Physics C}, 9(8):1281--1292,
  1998.

\bibitem{lagrava2012}
D.~Lagrava, O.~Malaspinas, J.~Latt, and B.~Chopard.
\newblock Advances in multi-domain lattice {B}oltzmann grid refinement.
\newblock {\em Journal of Computational Physics}, 231(14):4808--4822, 2012.

\bibitem{dupuis2003}
A.~Dupuis and B.~Chopard.
\newblock Theory and applications of an alternative lattice {B}oltzmann grid
  refinement algorithm.
\newblock {\em Physical Review E}, 67(6):066707, 2003.

\bibitem{openfoam}
{OpenCFD Ltd.}
\newblock {OpenFOAM}: The open-source {CFD} toolbox.
\newblock \url{https://www.openfoam.com}, 2026.
\newblock Accessed 9 July 2026.

\bibitem{sharp2026gpu}
T.~Sharp, M.~P. Borthakur, and S.~Melchionna.
\newblock Optimizing a production lattice {Boltzmann} solver for {GPUs}, level
  by level: what worked and what did not.
\newblock Submitted to Computation, 2026.

\bibitem{dubois1956}
A.~B. DuBois, S.~Y. Botelho, and J.~H. Comroe.
\newblock A new method for measuring airway resistance in man using a body
  plethysmograph: values in normal subjects and in patients with respiratory
  disease.
\newblock {\em Journal of Clinical Investigation}, 35(3):327--335, 1956.

\bibitem{ferris1964}
B.~G. Ferris, J.~Mead, and L.~H. Opie.
\newblock Partitioning of respiratory flow resistance in man.
\newblock {\em Journal of Applied Physiology}, 19(4):653--658, 1964.

\bibitem{pedley1970}
T.~J. Pedley, R.~C. Schroter, and M.~F. Sudlow.
\newblock The prediction of pressure drop and variation of resistance within
  the human bronchial airways.
\newblock {\em Respiration Physiology}, 9(3):387--405, 1970.

\bibitem{vignonclementel2006}
I.~E. Vignon-Clementel, C.~A. Figueroa, K.~E. Jansen, and C.~A. Taylor.
\newblock Outflow boundary conditions for three-dimensional finite element
  modeling of blood flow and pressure in arteries.
\newblock {\em Computer Methods in Applied Mechanics and Engineering},
  195(29--32):3776--3796, 2006.

\bibitem{pfaff2021}
T.~Pfaff, M.~Fortunato, A.~Sanchez-Gonzalez, and P.~W. Battaglia.
\newblock Learning mesh-based simulation with graph networks.
\newblock In {\em International Conference on Learning Representations (ICLR)},
  2021.

\bibitem{suk2024}
J.~Suk, P.~de~Haan, P.~Lippe, C.~Brune, and J.~M. Wolterink.
\newblock Mesh neural networks for {SE(3)}-equivariant hemodynamics estimation
  on the artery wall.
\newblock {\em Computers in Biology and Medicine}, 173:108328, 2024.

\bibitem{chikatamarla2006}
S.~S. Chikatamarla, S.~Ansumali, and I.~V. Karlin.
\newblock Entropic lattice {B}oltzmann models for hydrodynamics in three
  dimensions.
\newblock {\em Physical Review Letters}, 97(1):010201, 2006.

\bibitem{tosi2007}
F.~Tosi, S.~Ubertini, S.~Succi, and I.~V. Karlin.
\newblock Optimization strategies for the entropic lattice {B}oltzmann method.
\newblock {\em Journal of Scientific Computing}, 30(3):369--387, 2007.

\bibitem{latt2006}
J.~Latt and B.~Chopard.
\newblock Lattice {B}oltzmann method with regularized pre-collision
  distribution functions.
\newblock {\em Mathematics and Computers in Simulation}, 72(2--6):165--168,
  2006.

\bibitem{ladd1994}
A.~J.~C. Ladd.
\newblock Numerical simulations of particulate suspensions via a discretized
  {B}oltzmann equation. {P}art 1. {T}heoretical foundation.
\newblock {\em Journal of Fluid Mechanics}, 271:285--309, 1994.

\bibitem{kruger2017}
T.~Kr{\"u}ger, H.~Kusumaatmaja, A.~Kuzmin, O.~Shardt, G.~Silva, and E.~M.
  Viggen.
\newblock {\em The Lattice {B}oltzmann Method: Principles and Practice}.
\newblock Springer International Publishing, Cham, 2017.

\end{thebibliography}

\end{document}